%% file: main.tex
\newif\ifSubmissionAnonymous
\SubmissionAnonymousfalse
\ifSubmissionAnonymous
  \documentclass[sigplan,screen,nonacm,anonymous]{acmart}
\else
  \documentclass[sigplan,screen,nonacm]{acmart}
\fi

\AtBeginDocument{%
  }

\usepackage{source/tex/preample}
\input{source/tex/macros}

\makeatletter
\let\PaperInput\input
\def\input#1{%
  \IfBeginWith{#1}{algorithms/}{\PaperInput{source/#1}}{\PaperInput{#1}}}
\let\PaperIncludeGraphics\includegraphics
\def\includegraphics{%
  \@ifnextchar[{\PaperIncludeGraphicsOpt}{\PaperIncludeGraphicsNoOpt}}
\def\PaperIncludeGraphicsOpt[#1]#2{%
  \IfBeginWith{#2}{images/}
    {\PaperIncludeGraphics[#1]{source/#2}}
    {\PaperIncludeGraphics[#1]{#2}}}
\def\PaperIncludeGraphicsNoOpt#1{%
  \IfBeginWith{#1}{images/}
    {\PaperIncludeGraphics{source/#1}}
    {\PaperIncludeGraphics{#1}}}
\makeatother

\microtypesetup{expansion=false}
\AtBeginDocument{%
  \fancypagestyle{standardpagestyle}{%
    \fancyhf{}%
    }%
  \fancypagestyle{firstpagestyle}{%
    \fancyhf{}%
    }%
  \pagestyle{standardpagestyle}}

\title{Double-Ended Queues Based on Software Combining}
\ifSubmissionAnonymous
  \author{Anonymous Author(s)}
  \affiliation{%
    \institution{Anonymous Institution}}
\else
  \author[Fatourou]{Panagiota Fatourou}
  \affiliation{%
    \institution{ICS-FORTH \& University of Crete}
    \city{Heraklion}
    \country{Greece}}

  \author[Papadogiannakis]{Petros Papadogiannakis}
  \affiliation{%
    \institution{ICS-FORTH \& University of Crete}
    \city{Heraklion}
    \country{Greece}}

  \author[Arvanitakis]{Nikos Arvanitakis}
  \affiliation{%
    \institution{ICS-FORTH \& University of Crete}
    \city{Heraklion}
    \country{Greece}}

  \author[Arvanitakis]{Ajay Singh}
	\affiliation{%
	\institution{IIT Gandhinagar}
	\city{Gandhinagar}
	\country{India}}
\fi
\begin{document}

\begin{abstract}
\input{source/tex/abstract}
\end{abstract}

\keywords{double-ended queues, software combining, concurrency, persistence, non-volatile memory}

\maketitle

\input{source/tex/introduction}
\input{source/tex/preliminaries}
\input{source/tex/combimplementation}
\input{source/tex/perimplementation}
\input{source/tex/evaluation}
\section{Related Work}
\input{source/tex/related_work}

\input{source/tex/conclusion}

\bibliographystyle{ACM-Reference-Format}
\bibliography{source/bib/references,source/bib/references-PerUC}

\appendix
\input{source/tex/supplemental}

\end{document}

%% file: source/tex/macros.tex
\newcommand{\remove}[1]{}

\newcommand{\p}[1]{{\color{black} #1}\normalcolor}

\newcommand{\PF}[1]{}

\newcommand{\lef}[1]{}

\newcommand{\here}[1]{}

\newcommand{\PWB}[1]{pwb}

\newcommand{\pwbi}{\mbox{\texttt{pwb}}}

\newcommand{\psynci}{\mbox{\texttt{psync}}}

\newcommand{\CAS}{\mbox{\textit{CAS}}}

\newcommand{\PBComb}{{\sc PBComb}}

\newcommand{\CCQueue}{{\sc CC-Queue}}

\newcommand{\OneFile}{{\sc OneFile}}
\newcommand{\CXPUC}{{\sc CX-PUC}}
\newcommand{\CXPTM}{{\sc CX-PTM}}
\newcommand{\RedoOpt}{{\sc RedoOpt}}

\SetKw{Deque}{\textit{Deque}}
\newcommand{\CombDeque}[0]{{\sf CombDeque}}
\newcommand{\PerDeque}[0]{{\sf PerDeque}}

\newcommand{\PerDequeNoPer}[0]{{\sf PerDeque-NoPer}}
\newcommand{\CCSynch}{{\sf CC-Synch} }
\newcommand{\PBcomb}{{\sf PBcomb} }
\newcommand{\CCSynchElim}{{\sf CC-Synch-Elim} }
\newcommand{\PBStack}{{\sf PBStack} }
\newcommand{\PBQueue}{{\sf PBQueue} }

\newcommand{\DLeft}{\mbox{\tt DequeueLeft}}
\newcommand{\ELeft}{\mbox{\tt EnqueueLeft}}
\newcommand{\ERight}{\mbox{\tt EnqueueRight}}
\newcommand{\DRight}{\mbox{\tt DequeueRight}}
\newcommand{\CDLeft}{\mbox{\tt CombDequeueL}}
\newcommand{\CELeft}{\mbox{\tt CombEnqueueL}}
\newcommand{\CERight}{\mbox{\tt CombEnqueueR}}
\newcommand{\CDRight}{\mbox{\tt CombDequeueR}}

\newcommand{\NULL}{\mbox{\sc Null}}

\newcommand{\comnospace}{\mbox{$\triangleright$}}
\newcommand{\com}{\mbox{\comnospace\ }}

\renewcommand{\Deque}{\textit{Deque}}

%% file: source/tex/abstract.tex
In this paper, we present an efficient implementation of a concurrent double-ended queue (\Deque), 
which employs software combining to enhance performance. For systems with Non-Volatile Memory (NVM),
we provide a {\em persistent} implementation of a concurrent \Deque, 
i.e., an implementation that can recover the \Deque's state after failures. 
Experiments show that the proposed implementations have very good performance 
and are highly scalable.

%% file: source/tex/introduction.tex
\section{Introduction}
\label{sec:intro}

A vast amount of research work has focused on the design of fundamental concurrent data structures,
such as stacks and queues. Such data structures are widely used in many settings, 
including OS kernels, memory management, synchronization, scheduling, load balancing, 
and resource sharing. A double-ended queue (or \Deque) is 
a more complex data structure that supports enqueue and dequeue operations on both its endpoints,
thus providing the functionality of both a stack and a queue. 
{\Deque}s have several additional applications; for instance, they are often used to build undo-redo buffers, 
they are employed by work-stealing algorithms, as well as to store browsers' histories, etc.

In this paper, we present a new implementation of a concurrent \Deque,
called \CombDeque, which employs (software) combining to enhance performance. 
Software combining (or combining for short)~\cite{FK12ppopp,HIST10,FK11spaa,OTY99} is a low-cost synchronization technique,
which has been used to build highly-efficient fundamental data structures such as stacks and queues~\cite{FK12ppopp,HIST10}. 
%
Software combining employs a {\em request list} to store the synchronization requests of active threads.
After announcing its request by placing an element in the request list, a thread tries to acquire a lock.
The thread that manages to acquire the lock, called the {\it combiner}, serves, in addition to its own synchronization request, 
active requests announced by other threads. In the meantime, each active thread that does not hold the lock performs local spinning 
until either its request has been fulfilled by the combiner thread or the lock has been released.

The proposed \Deque\ implementation is based on \CCSynch, the state-of-the-art lock-based combining algorithm presented in~\cite{FK12ppopp}.
Specifically, it employs two instances of \CCSynch, one to synchronize operations performed at each endpoint of the \Deque,
resulting in high degree of parallelism. \CCSynch\ has very low synchronization overhead,
thus concurrent data structures based on it usually exhibit good performance.
CombDeque does not pay an excessive overhead in performance to provide its enhanced functionality.
The main design challenge is that the two combiners operate on the same linked list and must therefore be coordinated. 
The key idea in \CombDeque\ is to let each combiner execute the operations of one endpoint independently,
while using a small amount of synchronization only for boundary cases where the two endpoints meet.

CCQueue is outperformed only by queue implementations that are based on \texttt{Fetch\&Add} to achieve high degree of parallelism. 
The state-of-the-art such algorithm~\cite{LCRQ13}, called {\it CRQ}, uses a circular array to store the queue elements and two indexes,
\texttt{Head} and \texttt{Tail}, to point to the first and the last element of the queue, respectively. 
An extension of this algorithm~\cite{LCRQ13}, called {\it LCRQ}, links several instances of CRQ in a list
to address the limited array size problem. \texttt{Head} and \texttt{Tail} are \texttt{Fetch\&Add} objects
used by the dequeuers and the enqueuers to move forward,
choosing the position where they will attempt to enqueue their elements or from where they will attempt to dequeue
an element. 
Using ideas from these algorithms to come up with a \texttt{Fetch\&Add}-based concurrent \Deque\ with enhanced performance
in comparison to the proposed technique is an interesting open problem. 
We conjecture that there is no straightforward solution, since supporting decrements on \texttt{Head} and \texttt{Tail} 
to accommodate both types of operations at the two endpoints seems to be quite challenging. 

\CombDeque\ is {\it linearizable}. 
Designing a linearizable concurrent \Deque\
that exhibits good performance and scalability faces several challenges. 
First, supporting both enqueue and dequeue operations at each endpoint requires implementing additional functionality, 
which if it is not supported efficiently, can result in high performance overhead. 
%
Second, the fact that two combiners are employed, requires to synchronize them in the case that the \Deque\ is empty or contains just one element. 
This is not trivial to support when using combining. Our experiments show that
the proposed implementation efficiently addresses these challenges.

A second major contribution of this paper is a {\it persistent}  concurrent Double-Ended Queue for systems with Non-Volatile Memory (NVM).
NVM is an emerging memory
technology which attempts to combine the speed
of volatile DRAM, with the persistence characteristics of secondary storage.
This enables research on persistent (or recoverable) 
data structures. A persistent data structure
can recover its state after a system crash (or termination).
We propose a persistent \Deque\ implementation, called \PerDeque. 
To the best of our knowledge, this is the first specialized persistent \Deque\ that is proposed in the literature.
However, there are a lot of general
techniques \cite{CFP20eurosys,PBC,BC+20,CD+14-I,CC+11-I,IKK16,LI+18,PMDK-web,RC+19,VT+11,XIS21} that can be used to implement any persistent concurrent data 
structure, albeit not without significant cost.

Implementing concurrent data structures is 
challenging on its own. When persistence should also be supported, the difficulty 
increases further. To design efficient persistent algorithms, we need to respect
a number of persistence principles~\cite{AB+21,PBC}, crucial for performance. For instance, one of
them states that the number of persistence instructions executed should be as low
as possible. It is also important that persistence instructions on highly contended shared variables
are avoided. Our algorithm has been designed to respect these principles, and thus, it has good performance.  

%% file: source/tex/preliminaries.tex
\section{Model}
\label{sec:prelim}

We consider a shared-memory system where n threads are running concurrently
and asynchronously. The threads communicate by accessing shared variables.
On a shared variable \texttt{V} , a thread can atomically execute any of the following
operations: (a) \texttt{Read(V )}, which returns the value of \texttt{V}; (b) \texttt{Write(V , v)}, which
writes the value \texttt{v} into \texttt{V} and returns ack; (c) \texttt{CompareAndSwap(V , vold, vnew)}
(also called \CAS) which compares the current value of \texttt{V} with \texttt{vold}, and if they
are the same, it writes the value of \texttt{vnew} into \texttt{V} and returns TRUE; otherwise \texttt{V}
does not change and FALSE is returned; (d) \texttt{Swap(V , v)} (also called \texttt{Get\&Set}),
which changes the value of \texttt{V} to \texttt{v} and returns the previous value of \texttt{V} . These
operations are provided in the instruction sets of modern architectures. Our implementation did not require additional memory
fences on the machine used in the experimental evaluation.

An implementation of a concurrent data structure uses a set of shared variables to store its data,
and for each thread and each operation it supports, it
provides an algorithm to implement the operation. The execution interval of an
operation $op$ starts with its invocation and finishes with its response (if there is
one), otherwise it is the suffix of the execution that starts with the invocation
of $op$. If $op$ has a response it is complete, otherwise it is incomplete.

A concurrent implementation is called {\it linearizable} if for every execution $e$ it produces,
there is a serial execution $\sigma$ of all complete
operations of $e$ (and some of the incomplete ones), such that every operation
in $e$ that appears in $\sigma$ has the same response in both executions.

In a setting that provides Non-Volatile Memory (NVM), an algorithm is
called {\it persistent} (or {\it recoverable}, or {\it durable}), when its state can be recovered
after a system crash (or termination). We consider that a crash may occur at
any point during the execution. When a crash occurs, all data stored in volatile
memory (i.e., in a cache or in DRAM), is lost. However, the variables that have
been written back (persisted) to NVM retain their values.

A shared variable \texttt{V} stored in persistent memory can be written back using the
following instructions (explicit epoch persistency~\cite{IMS16}): (a) \texttt{pwb} asynchronously
writes back (or persists) the value of \texttt{V} in NVM (due to the asynchronous nature of \texttt{pwb},
it is not guaranteed that \texttt{V} will have be written back in
NVM after the execution of a \texttt{pwb}); (b) \texttt{pfence} ensures that all \texttt{pwb}s that are
issued before the \texttt{pfence} will actually be written back before all \texttt{pwb}s issued after
it; (c) \texttt{psync} force-executes all the write-backs that previous \texttt{pwb} operations
have issued.

A persistent implementation is {\it durably linearizable}~\cite{IMS16}, if in every execution
$e$ that can be produced by the implementation, the effects of all operations that have been completed before a
crash (as well as of some that are still active at the time of the crash), are
reflected at the recovered state after the crash. An implementation usually employs a \texttt{Recover} function, which is
a routine executed at recovery time. The \texttt{Recover} function is either executed
once by the system, or instances of it are executed by each thread. When the
recovery function is empty, we say that the algorithm ensures the null recovery
property. Null recovery is desirable, as it implies that the recovery cost for the
algorithm (i.e., the cost to recover it after a failure) is zero. The persistence cost
of an execution is the cost caused by the execution of its persistence instructions
to ensure recoverability.

%% file: source/tex/combimplementation.tex
\section{The CombDeque Algorithm} \label{sec:imple}
\label{sec:combdeque}

\subsection{Operations executed by the combiner}
In \CombDeque, the \Deque\ is implemented as a doubly-linked list, with two sentinel
nodes, one at each endpoint
of the list. When the \Deque\ is empty, the list contains just the 
two sentinels. \CombDeque\ uses two pointers,  \texttt{LeftTail}
and \texttt{RightTail}, pointing to the two sentinels. 
Two instances of \CCSynch, the state-of-the-art combining algorithm~\cite{FK12ppopp},
are employed, one for each endpoint of the list, to manipulate concurrent requests
for executing operations at each endpoint. 
This implies that 
at most one thread (albeit different in time) will be executing enqueue and dequeue operations at each side.
Therefore, at most two threads, in total, operate concurrently on the list at each point in time.
This design keeps operations on different endpoints mostly independent: the only cases that need
coordination are those where operations from the two endpoints may affect the same boundary node.

\p{
In \CombDeque, this synchronization is implemented by utilizing a 
\texttt{CompareAndSwap} object, called \texttt{type}, in each node of the
linked list. The struct of such a node, which we call \texttt{DNode}
is provided in Algorithm~\ref{alg:casstructs}. The \texttt{type} field
of a node identifies whether a node is a left or right sentinel, or a
node containing a value. Algorithm~\ref{alg:casstructs} provides also 
algorithms for \CELeft\ and \CDLeft, which implement
the corresponding operations of the \Deque. The algorithms for \CERight\ 
and \CDRight, that are executed by the right combiner to apply an \ERight\ and \DRight, respectively,
are symmetrical.
}

\input{algorithms/casstructs}

\p{
\CELeft\ appends a new \texttt{DNode}, \texttt{nd}, at the left endpoint of the list, which will
play the role of the new left sentinel \texttt{DNode}. The new value is stored
in the \texttt{DNode} pointed to by \texttt{LeftTail}, which was the previous left
sentinel. Finally, the node is marked as a non-sentinel \texttt{DNode}. The order that
these changes take place is important for correctness. In more detail,
a \CELeft\ operation creates a \texttt{DNode}, \texttt{nd}, on line~\ref{cas:createnode}.
It initializes its \texttt{type} to \texttt{LEFT\_SENT} (line~\ref{cas:setsent}), which declares it as a left
sentinel, and sets its \texttt{left} pointer to point to NULL, and its
\texttt{right} pointer to point at the node pointed to by \texttt{LeftTail} (lines~\ref{cas:pointer0}-\ref{cas:pointer1}). 
It then stores the value
to be enqueued in the \texttt{val} field of the current left tail, sets its
\texttt{left} pointer to point to the newly appended node, changes the \texttt{LeftTail} to point to the new node, and changes the old Tail's
\texttt{type} to \texttt{NORMAL} (lines~\ref{cas:finishupstart}-\ref{cas:finishupend})
}

\p{
During \CDLeft\, the left combiner first reads a pointer to the node \texttt{nd}
that it will attempt to dequeue (line~\ref{cas:obtainref}); \texttt{nd} is the node
that is pointed to by the \texttt{right} field
of the \texttt{LeftTail} (as the \texttt{LeftTail} itself is a sentinel).
Then it executes a \texttt{CompareAndSwap} to check whether the
\texttt{type} of \texttt{nd} is \texttt{NORMAL} and changes it to 
\texttt{LEFT\_SENT} (line~\ref{cas:cas}).
If the \CAS\ returns \textbf{true}, this means that \CDLeft\ changed the
value of \texttt{type}, and can now safely dequeue \texttt{nd}, which it does
by setting the \texttt{LeftTail} to point to \texttt{nd}. Finally, it 
returns the value that remains stored in \texttt{nd} (lines~\ref{cas:retstart}-\ref{cas:retend}). 
If the \CAS\ operation returns \textbf{false},
that means that the right combiner, running the symmetrical opposite of
this \CDLeft algorithm, has executed the \CAS\ first, and 
the \texttt{type} of \texttt{nd} has already changed to \texttt{RIGHT\_SENT}.
}

\subsection{Design rationale and correctness intuition}
Using two \CCSynch\ instances allows operations on the two endpoints to proceed in parallel. A
single instance would make every \Deque\ operation pass through the same combiner, serializing
operations even when they access different endpoints. With two instances, operations issued at the
same endpoint are still serialized by the corresponding combiner. Thus, for example, a batch of
\DLeft\ and \ELeft\ operations cannot race with itself as it is executed sequentially by the left
combiner.

The remaining interactions are between the two endpoint combiners. Insertions do not remove or
claim nodes from the other side of the list: an insertion writes the value in the current sentinel
of its own endpoint, appends a new sentinel, and then marks the previous sentinel as a normal
node. Therefore, an opposite-side deletion can be linearized either before or after such an
insertion, depending on whether it observes the inserted node. Deletions from opposite endpoints
target different normal nodes whenever the \Deque\ contains at least two elements. The only
case in which they can target the same normal node is when the \Deque\ contains a single element.
In that case, the \CAS\ on the node's \texttt{type} field chooses exactly one successful deletion:
the successful \CAS\ linearizes the winning dequeue, while the other combiner observes that the
node has already become the opposite sentinel and returns \EMPTY. This is the only point where
the two combiners must agree on which endpoint removes the shared last element.

\subsection{{\CCSynch} in \CombDeque}
\CombDeque\ utilizes two instances of \CCSynch~\cite{FK12ppopp}
for handling concurrent operations at each of its endpoints. 
We have extended \CCSynch\ to support elimination~\cite{HSLS21}[Chapter 11.3]:
when a combiner has to execute an enqueue and a dequeue operation, 
because these two operations cancel each other out, the combiner
can simply pass the input value of the enqueue as the
return value of the dequeue, without ever accessing the \Deque; this
enhances performance. 
We call the resulting algorithm \CCSynchElim.
\CombDeque\ uses this elimination-enhanced synchronization path for the operations performed
at each endpoint. The part of the synchronization protocol inherited from \CCSynch\ follows the
presentation in \cite{FK12ppopp}.






To implement elimination, each combiner maintains
a local private stack where it puts the operation it gets from 
\CCSynch's request list. For each operation it considers,
the combiner does the following: If the stack is empty, it pushes
the operation on the stack, otherwise it checks the top element
of the stack. If the operation on the top element is of different
type than the one that is considered, the combiner removes the top
element of the stack and eliminates its corresponding operation
with the currently considered operation. Otherwise, the combiner
pushes the new operation into the stack. As soon as the combiner
traverses \textit{h} nodes of the shared requests list (or reaches
its end), the stack is either empty, or it contains operations
of just one type. This is so, due
to the elimination that is applied. After the combining cycle is done, if the stack is empty, the
combiner returns. If there are operations in the stack, the
combiner applies them to the doubly-linked list that 
implements the \Deque\ before it returns. 
The elimination stack is implemented as a bounded array stack
with a maximum size equal to \textit{h} (the maximum number of nodes traversed by the combiner). 
Each endpoint uses its own stack.

\remove{
In lines \ref{selim:0}-\ref{selim:1}, we have figured out that \texttt{a} is the 
node that holds the enqueue request,
which means that we feed its argument to \texttt{b}'s return
value (line \ref{selim:0}), mark \texttt{b} as completed, and then declare
\texttt{a}'s return value as \textit{ENQUEUE\_SUCCESS}, before
marking it as completed as well. We then set both nodes'
\texttt{wait} fields to \textbf{false}, that way the threads
waiting at Algorithm ~\ref{alg:elccsynch} - line \ref{ccse:0} will
stop local-spinning and see their return value before proceeding.
What happens in lines \ref{selim:2}-\ref{selim:3} is exactly symmetrical to lines \ref{selim:0}-\ref{selim:1},
as \texttt{b} is now the node storing the enqueue operation.
}

%% file: source/algorithms/casstructs.tex
\begin{algorithm}
\caption{CombDeque: Node Structure and operations applied by the left combiner.} \label{alg:casstructs}

\BlankLine

\textbf{enum} DequeNodeType \{
    \indent{\texttt{NORMAL},}
    \indent{\texttt{LEFT\_SENT},}
    \indent{\texttt{RIGHT\_SENT}}
\}

\BlankLine

\Struct{\DNode}{
    \textbf{int} \mbox{val}\;
    \textbf{DequeNodeType} \mbox{type}\;
    \textbf{DequeNode} \mbox{*left}\;
    \textbf{DequeNode} \mbox{*right}\;
}

\DNode\ *LeftTail, *RightTail\; 
{\com{initially, LeftTail points to a sentinel node
which contains $(\bot,\texttt{LEFT\_SENT},\texttt{NULL},\mbox{RightTail})$}}\;
{\com{initially, RightTail points to a sentinel node
which contains $(\bot,\texttt{RIGHT\_SENT},\texttt{NULL}, \mbox{LeftTail})$}}\;
\BlankLine

\Fn{CombEnqueueL(\DNode{} *\mbox{LeftTail}, \textbf{int} \mbox{x})} {
    $\DNode{} *\mbox{nd} = \textbf{allocateNode}()$\label{cas:createnode}\;
    $\mbox{nd}\rightarrow\mbox{type} = \texttt{LEFT\_SENT}$\label{cas:setsent}\;
    $\mbox{nd}\rightarrow\mbox{right} = \mbox{LeftTail}$\label{cas:pointer0}\;
    $\mbox{nd}\rightarrow\mbox{left} = NULL$\label{cas:pointer1}\;
    $\mbox{LeftTail}\rightarrow\mbox{val} = \mbox{x}$\label{cas:finishupstart}\;
    $\mbox{LeftTail}\rightarrow\mbox{left} = \mbox{nd}$\;
    $\mbox{LeftTail} = \mbox{nd}$\;
    $\mbox{LeftTail}\rightarrow\mbox{right}\rightarrow\mbox{type} = \texttt{NORMAL}$\label{cas:finishupend}\;
}

 \Fn{CombDequeueL(\DNode{} *\mbox{LeftTail})} {
     $\DNode{} *\mbox{nd} = \mbox{LeftTail}\rightarrow\mbox{right}$\label{cas:obtainref}\;
     \If{$\textbf{CAS}(\&(\mbox{nd}\rightarrow\mbox{type}), \texttt{NORMAL}, \texttt{LEFT\_SENT})$} {\label{cas:cas}
         $\mbox{LeftTail} = \mbox{nd}$\label{cas:retstart}\;
         $\textbf{free}(\mbox{LeftTail}\rightarrow\mbox{left})$\;
         $\textbf{return}$ $\mbox{nd}\rightarrow\mbox{val}$\label{cas:retend}\;
     }
     $\textbf{return}$ \texttt{EMPTY}\label{cas:retempty}\;
 }

\end{algorithm}

%% file: source/tex/perimplementation.tex
\section{The PerDeque Algorithm} \label{sec:perimple}

\subsection{Overview}
As with \CombDeque, \PerDeque\ utilizes a doubly-linked list $L$ of 
nodes and two instances of a state-of-the-art persistent combining protocol~\cite{PBC},
called \PBComb, which is used to synchronize 
requests at each endpoint of the list. Thus,
at most a single thread operates at each of the endpoints of the \Deque\
at any given time. 

\PerDeque\ employs a single-sentinel node, placed in the "middle" of 
the list. Initially, the list contains only the sentinel node. 
Two pointers, \texttt{leftTail} and \texttt{rightTail} are used, which initally point to the sentinel node. 
The combiner of each side can only enqueue or dequeue nodes 
strictly on its own side of the sentinel.
\PerDeque\ employs elimination~\cite{HSLS21} at each endpoint. In structures with a single
access point such as stacks (or \Deque s), elimination can be applied to pass the values being enqueued by the enqueuers
directly to the return value of the dequeuers, omitting costly data structure operations.
In the case of \PerDeque\ this boosts performance, but more importantly, it guarantees that all operations 
to be executed by a combiner at the same endpoint are of one kind
(either all enqueues or all dequeues).
This is a a crucial assumption in the design of our peristent algorithm. 

To execute an \ELeft\ operation, the current left combiner appends the new node as the last node 
at the left endpoint of $L$ (thus on the left of the sentinel node). The right combiner 
acts similarly but at the right endpoint. Thus, no synchronization is needed between
the two combiners, while performing enqueue operations. 
When a combiner executes a \DLeft\ operation, it attempts to dequeue the last node on the left side of the list.
If the combiner reaches the sentinel node, it is not allowed to move forward bypassing it.

Aparently, no synchronization is needed between two combiners executing dequeues, 
provided that there are enough nodes to be dequeued by each of them on each side of the sentinel node.
However, when the nodes on e.g., the left side of the sentinel node are not enough, 
synchronization is needed. 
Note that the combiner cannot simply return \EMPTY\ in this case, 
as the \Deque\ may have elements on the other side. 
The solution we explored involves the 
combiner that came across an empty 
dequeue operation asking the other combiner to move the sentinel towards its own tail, thus conceding
elements to the empty side. When a combiner comes across a request by another combiner, instead of 
executing a \Deque\ operation, it moves the sentinel towards its endpoint. This way, combiners help each other. This cooperation goes both 
ways.

\subsection{Basics of PBComb} 
\PerDeque\ uses two instances of \PBComb~\cite{AB+21}, one
for each endpoint of the \Deque. Below, we briefly present the pseudocode of \PBcomb,
which appears in the black parts of Algorithms~\ref{alg:pbstructs} and~\ref{alg:pbdequecomb}.
There are two copies of the functions provided in these algorithms, one for each side.
The suffix to their name indicates the side. We provide pseudocode only for the left side 
(pseudocode for the right side is symmetric). The red parts of the code are the additions needed to implement \PerDeque, the
\Deque\ we propose on top of \PBComb.

\input{algorithms/pbstructs}

\input{algorithms/pbdeque_comb}

To explore \PBComb\ without the additions of \PerDeque\ to it, let's focus on the black text of Algorithms~\ref{alg:pbstructs} and~\ref{alg:pbdequecomb}.
\PBcomb\ uses a request array (Algorithm~\ref{alg:pbstructs}, line \ref{"pb:requestarray"}), \texttt{Request\_L}, of \texttt{RequestRec} objects, one corresponding to each of the $n$ 
threads, to store requests. The \texttt{RequestRec} object (lines \ref{"pb:requestrecstart"}-\ref{"pb:requestrecend"})
in \texttt{Request\_L[i]} includes the function thread $i$ wants to currently
execute, the arguments for it, and an \texttt{activate} bit, which, when equal to the 
\texttt{Deactivate[i]} bit in the \texttt{StateRec} structure, indicates that the request has 
been completed and is not pending. Finally, \texttt{RequestRec} stores a \texttt{valid} bit used
mostly when recovering data after a termination.
The \texttt{MemState} array (line~\ref{"pb:memstatearray"}) consists of two \texttt{StateRec} structs, one of them being the 
active one at any given time; this is the one pointed to by \texttt{MIndex}. 
The \texttt{StateRec} struct (lines~\ref{"pb:staterecstart"}-\ref{"pb:staterecend"})
stores an array, \texttt{RetVal[n]}, which contains one return value 
for each thread, and an array, \texttt{Deactivate[n]}, 
which is used to determine whether a request is active. It also contains
a field, \texttt{st}, which is a pointer to the actual state of the data
structure, in our case to a struct of type \texttt{State} (lines \ref{"pb:statestart"}-\ref{"pb:stateend"}). 
The lock that is used by the threads to compete in order to choose the combiner, is 
implemented by an integer, called \texttt{Lock\_L} (line \ref{"pb:lock"}). When the value of \texttt{Lock\_L} is odd, 
the lock is taken, whereas an even value in \texttt{Lock\_L} indicates that the lock is released.

To apply an operation on the left side of the \Deque\ (the other case is symmetric), 
a thread $i$ executes \texttt{PerDeque\_L} (lines~\ref{pb:perdeq1}-\ref{pb:perdeq3}).
It first announces its request in \texttt{Request\_L[i]}, and then it  calls
\texttt{PerformRequest\_L}() to ensure that its request will be executed.
Algorithm \ref{alg:pbstructs} shows the code for \texttt{PerformRequest\_L}.
In lines \ref{"pbe:trylockstart"}-\ref{pbe:3}, the thread tries to acquire
the lock. If it succeeds, it breaks and goes to line \ref{"pbe:combine"}, where the \texttt{Combine\_L} routine
is called, which contains the combiner code. If the thread fails to acquire the lock, it increments its local copy of the lock's 
value (line \ref{"pbe:incrementlocal"}) in order to compute the updated value (note that the lock's value has been increased
by another thread's \CAS), and waits until the actual lock's value changes 
(line \ref{"pbe:waituntilchange"}). Once the lock is released, the thread checks whether its 
request has been completed (line \ref{pbe:0}), and if this is so, it returns its corresponding return 
value (line \ref{"pbe:returncorresponding"}). In the opposite case, the thread starts over.

The pseudocode for the combiner is provided in Algorithms~\ref{alg:pbdequecomb} and~\ref{alg:pbelim}. 
The combiner copies the active \texttt{StateRec} into the inactive one (Algorithm~\ref{alg:pbdequecomb} lines \ref{pbdc:0}-\ref{pbdc:x}) 
and works on the inactive one. It iterates through the request
array and for each request recorded there, it first checks if the
request is still pending (line \ref{pbdc:checkpending}) and if this holds, it  applies the request to the state  of the object
(line \ref{pbdc:storeret}). Once a request is completed, its corresponding return value gets 
updated (lines \ref{pbdc:storeret} \& \ref{pbdc:feedret}), and the \texttt{Deactivate} value is set to mark the request as completed (line \ref{pbdc:setdeac}).
After iterating the array, the combiner persists the inactive \texttt{StateRec} copy (lines \ref{pbdc:persistinactivestart}-\ref{pbdc:persistinactiveend}), 
and sets \texttt{MIndex} to its index (line \ref{pbdc:setmindex}), so that it is now the new active copy. 
Afterwards, it persists the \texttt{MIndex} variable (lines \ref{pbdc:persistmindexstart}-\ref{pbdc:persistmindexend}) and releases the lock. 
Finally, it returns the return value stored in the thread's own corresponding 
index.

\input{algorithms/pbelim}

\subsection{PerDeque on top of PBComb}
The necessary modifications and extensions 
are shown in Algorithms~\ref{alg:pbstructs},~\ref{alg:pbdequecomb} and~\ref{alg:pbelim}
in red. 
The state of the \Deque\ (see \texttt{State} in Algorithm~\ref{alg:pbstructs}) consists of 
two pointers, leftTail and rightTail, pointing to each of the endpoints, as well as
an additional pointer, Sentinel, pointing to the sentinel node. 
The global structure consists of the same variables as
in the regular {\sf PBComb} algorithm, but 
two instances are now needed, one for each of the endpoints of the \Deque.
Additionally, two shared variables, \texttt{ReqFlag} and \texttt{comb} are used.
\texttt{ReqFlag} is a \CAS\ Object which is used before a combiner tries to post a request to the other. This is done
because if they both were to try at the same time, deadlock would occur as they would both wait for the other to complete
their request. The \texttt{comb} integer stores the identifier of the combiner (if any) that has posted
a request to the other side. A shared \texttt{State} object, called \texttt{tempState}, is employed as a communication medium
to transfer data from one endpoint to another when needed, as they do not normally communicate in any other way (explained
in more detail in the algorithm analysis below).

We describe the changes from \PBComb\ below.
Like in \PBComb, a thread manages to become the combiner once it executes the break on line \ref{pbe:3}  (Algorithm \ref{alg:pbstructs}).
A thread that does not act as a combiner waits while executing the loop of lines~\ref{pbs:loopstart}-\ref{pbs:loopend}.
In line~\ref{pbe:2} (which takes place after the combiner's lock has been released, meaning the combiner $C_{prev}$
that was operating on the endpoint has returned), a thread checks if its identifier is equal to \texttt{comb}. If
this is true, the thread is a combiner on the other side and has requested a sentinel move. In this case,
the thread must update \texttt{tempState} to reflect the updates done by $C_{prev}$ (line~\ref{pbs:updatets}).
Regardless of whether the current thread is the other side's
combiner or not it will now return the value stored in the proper index of the \texttt{RetVal} array.

The code in lines \ref{pbdc:0}-\ref{pbdc:1} of Algorithm \ref{alg:pbdequecomb} is the elimination 
section of the combiner code. 
An array-based stack, called \texttt{EliminationStack\_L}, stores 
indices to the appropriate request array's elements, where the operations are announced.
The stack is manipulated as follows. 
If it is empty, the index of the operation in the request array is 
pushed into the stack. If the stack is not empty, the request indicated by the 
top index of the stack is compared to the current operation to check whether 
they can be eliminated (line \ref{pbdc:7}). If they cannot, the current operation is also
pushed to the stack, otherwise, elimination occurs.

In line \ref{pbdc:3}, the combiner checks if the current operation \textit{op} is of type 
\texttt{MoveSentinel}. This type of operation can only be there because the request 
has been posted from one combiner, e.g., the right, to the other combiner's request array. 
In this case, since the operation is invoked at the right endpoint, elimination with operations invoked
in the left endpoint cannot occur since it would violate correctness. This is why \textit{op} has to be executed before we attempt to
eliminate it. The operation is executed in an identical manner to the operations
executed by standard {\sf PBComb} (lines \ref{pbdc:5}-\ref{pbdc:6}).

After elimination has finished, the combiner has to iterate the elimination 
stack and execute any operations that were not eliminated (lines \ref{pbdc:finalexecstart}-\ref{pbdc:finalexecend}). 
This elimination scheme has a non-negligible performance cost. It is however necessary 
because the correctness of \PerDeque\ is based on the fact that all the operations to be applied
by a combiner are of the same type. For achieving better performance and a good elimination degree,
\PerDeque\ employs the sharded elimination technique~\cite{SMF26PPoPP} before reverting to the elimination scheme presented above. 
Sharded elimination does not ensure that all operations that remain to be applied on each endpoint of the \Deque\
are of the same type, so both schemes are needed.

After elimination, if the combiner comes across an empty Dequeue while serving the remaining operations 
(line~\ref{pbdc:trypoststart} evaluates to true), 
it uses the {\it ReqFlag} CAS object to make sure that it has permission to 
post requests to the other side, and it tries to get permission if it does not have it.
A side will not get permission only if the other side already  has 
the permission. This is necessary, as giving permission to both sides could result in 
deadlocks. \texttt{ReqFlag} acts as a lock to avoid deadlocks. If the left 
combiner manages to obtain permission, it posts a \texttt{MoveSentinel} request 
 on the right side's request array
at the index equal to its own identifier (line \ref{pbdc:post})
and sets the \texttt{comb} integer to its own identifier. 
Then, the combiner calls \texttt{PerformRequest\_R}.
If does so to ensure that its \texttt{MoveSentinel} request has been completed before the combiner proceeds, because, for example, a combiner may not 
exist on the right side to see and serve the request on time.
Then, it checks if the return value is larger than 0 (line~\ref{pbdc:movefail}), meaning the \texttt{MoveSentinel} request
succeeded (the other side had elements to borrow). If this is the case, the current \texttt{MemState} is updated with the values of \texttt{tempState}, which will
have been set by the current combiner before returning from its \texttt{PerformRequest\_R} call. It then tries to apply the
dequeue operation again. Notice that the request lock has not been released yet, so the other combiner cannot request the move
of the sentinel before this operation takes place, ensuring progress. If the \texttt{MoveSentinel} request failed, \EMPTY\ is returned,
which is correct as the only case when it fails is when the other side of the sentinel also contains no elements.
The \texttt{ReqFlag} is then released. If the combiner did not manage to change \texttt{ReqFlag}, the loop starts over. 
An \EMPTY\ return value would be incorrect in this case, because the fact that the
other combiner holds the \texttt{ReqFlag} indicates there may be nodes on the other side of the sentinel, because the 
sentinel was recently moved due to a request by the other combiner.

When all operations in the elimination stack have been applied, the combiner thread $t_i$ (which operates e.g. on the left endpoint) invokes similar steps as in \PBComb\ to
write back the new values to persistent memory and release the lock. 
Thread $t_i$ then checks whether its identifier
is equal to \texttt{comb}. If this is true, $t_i$ was also the combiner on the right endpoint that issued
a \texttt{MoveSentinel} request. In this case,
$t_i$ has to assign the values of the updated state to \texttt{tempState}.
In all cases, it then has  to check whether its request has been completed. This is false only if line~\ref{pbdc:skip} was executed when
\texttt{q} (declared on line~\ref{pbdc:declq}) was $t_{i}$'s identifier.
A false value here means that $t_i$ requested a Dequeue operation which
returned \EMPTY\ and no \texttt{MoveSentinel} was attempted because the other combiner held the \texttt{ReqFlag} \CAS\ object at that time, meaning there could
have been nodes to return on the other side but we do not know yet. In this case, \texttt{PerformRequest\_L} starts over for
$t_i$. Otherwise, the proper return value from the return value array is returned.

The code for \texttt{Eliminate\_L} is quite simple (Algorithm~\ref{alg:pbelim}). The id of the threads 
that posted the operations that are being eliminated are given to the function
as arguments. \texttt{Eliminate\_L} finds out which request is the enqueue (line \ref{el:0}).
If $p_0$ posted the enqueue (lines \ref{el:1}-\ref{el:2}), the value \texttt{ENQUEUE\_SUCCESS} is 
stored in $p_0$'s return value, while $p_0$'s argument is stored as the return
value of $p_1$, which is the dequeue. The opposite happens if $p_1$ is the 
enqueue (lines \ref{el:3}-\ref{el:4}). Finally, both requests are marked as completed on lines
\ref{el:5}-\ref{el:6}.

Persistence in \PerDeque\ is achieved in the same way as in \PBComb. 

%% file: source/algorithms/pbstructs.tex
\begin{algorithm}

\caption{PerDeque Structs \& routines - Pseudocode for thread $i$} \label{alg:pbstructs}
\DontPrintSemicolon
\SetArgSty{upshape}

\Struct{RequestRec}{\label{"pb:requestrecstart"}
    \textbf{Function} *func\;
    \textbf{Argument} args\;
    \Bool{activate}\;
    \Bool{valid}\;
}\label{"pb:requestrecend"}

\textcolor{red} {
\Struct{State}{\label{"pb:statestart"}
    \textbf{Node} *$\mbox{leftTail}$\;
    \textbf{Node} *$\mbox{sentinel}$\;
    \textbf{Node} *$\mbox{rightTail}$\;
}}\label{"pb:stateend"}

\Struct{StateRec}{\label{"pb:staterecstart"}
    \textbf{State} *st\;
    \textbf{ReturnValue} $\mbox{RetVal}[\mbox{n}]$\;
    \Bool{$\mbox{Deactivate}[\mbox{n}]$}
}\label{"pb:staterecend"}

\textbf{shared StateRec} \mbox{MemState\_L[2]}\label{"pb:memstatearray"}\;
\textbf{shared int} \mbox{MIndex\_L},  \mbox{Lock\_L},  \mbox{LockVal\_L}\; \label{"pb:lock"}
\textbf{shared RequestRec} \mbox{Request\_L[nthreads]}\label{"pb:requestarray"}\;

\com{integer pointers of $State$
point to vars below}\;
\textcolor{red}{\textbf{shared int} \mbox{ReqFlag}, \mbox{comb}}\;
\textcolor{red}{\textbf{shared State} \mbox{tempState}}\;

\BlankLine

\Fn{PerDeque\_L(\textbf{Function} *\mbox{func}, \textbf{Argument} \mbox{Args}, \textbf{int} \mbox{seq})}{ \label{pb:perdeq1} 
    $\mbox{Request\_L}[\mbox{i}] = (\mbox{func}, \mbox{Args}, 1 - \mbox{Request\_L}[\mbox{i}].\mbox{activate}, 1)$\;
    \Return{\textbf{PerformRequest\_L}()}   \label{pb:perdeq3}
}

\Fn{PerformRequest\_L()} {
    \textbf{int} \mbox{lval}\label{"pbe:trylockstart"}\;
    \While{$\TRUE$} { \label{pbs:loopstart}
        $\mbox{lval} = \mbox{Lock\_L}$\;
        \If{$\mbox{lval}$ \textbf{mod} 2 $= 0$} {
            \lIf{\textbf{CAS}$(\&\mbox{Lock\_L}, \mbox{lval}, \mbox{lval}+1)$}{\textbf{break}}\label{pbe:3}
            $\mbox{lval} = \mbox{lval} + 1$\label{"pbe:incrementlocal"}\;
        }
        \textbf{wait until }$\mbox{Lock\_L} \neq \mbox{lval}$\label{"pbe:waituntilchange"}\;
        \If{$\mbox{Request\_L}[\mbox{i}].\mbox{activate} = \mbox{MemState\_L}[\mbox{MIndex\_L}].\mbox{Deactivate}[\mbox{i}]$} {\label{pbe:0}
            \lIf{$\mbox{LockVal\_L} \neq \mbox{lval}$}{\textbf{wait until } $\mbox{Lock\_L} \neq \mbox{lval} + 2$}
            \textcolor{red}{\If{$\mbox{comb} = \mbox{i}$} {\label{pbe:2}
                $\mbox{tempState} = \mbox{MemState\_L}[\mbox{MIndex\_L}]$\;\label{pbs:updatets}
            }}
            \Return{$\mbox{MemState\_L}[\mbox{MIndex\_L}].\mbox{RetVal}[\mbox{i}]$}\label{"pbe:returncorresponding"}\;
        }
    } \label{pbs:loopend}
    $\mbox{ret} = \textbf{Combine\_L}()$\label{"pbe:combine"}\;
    \Return{$\mbox{ret}$}\;

}
\end{algorithm}

%% file: source/algorithms/pbdeque_comb.tex
\begin{algorithm*}
\caption{Pseudocode for left combiner - Thread $i$} \label{alg:pbdequecomb}
\DontPrintSemicolon
\SetArgSty{upshape}
\SetInd{0.2em}{0.5em}

\Fn{Combine\_L() $\rightarrow$ \Retval}{
    \textbf{int} \mbox{ind} $= 1 - \mbox{MIndex\_L}$\label{pbdc:0}\;
    $\mbox{MemState\_L}[\mbox{ind}] = \mbox{MemState\_L}[\mbox{MIndex\_L}]$\;   \label{pbdc:x}
    \For{$\mbox{q} \leftarrow 0$ to $\mbox{nthreads}-1$}{ \label{pbdc:elimstart}
        \lIf{$\mbox{Request\_L}[\mbox{q}].\mbox{activate} = \mbox{MemState\_L}[\mbox{ind}].\mbox{Deactivate}[\mbox{q}]$ \textbf{or} 
        $\mbox{Request\_L}[\mbox{q}].\mbox{valid} = \FALSE$} { $\textbf{continue}$ }\label{pbdc:checkpending}\textcolor{red}{
        \If{$\mbox{Request\_L}[\mbox{q}].\mbox{func} == \texttt{MoveSentinel}$} {\label{pbdc:3}
            $\mbox{ret} = \textbf{apply}(\mbox{Request\_L}[\mbox{q}].\mbox{func})$\;
            $\mbox{MemState\_L}[\mbox{ind}].\mbox{RetVal}[\mbox{q}] = \mbox{ret}$\label{pbdc:5}\;
            $\mbox{MemState\_L}[\mbox{ind}].\mbox{Deactivate}[\mbox{q}] = \mbox{Request\_L}[\mbox{q}].\mbox{activate}$\label{pbdc:6}\;
        }
        \lElse {
            \If{$\textbf{StackTop}(\mbox{EliminationStack\_L}) \neq -1$ \textbf{and} $\mbox{Request\_L}[\textbf{StackTop}(\mbox{EliminationStack\_L})].\mbox{func} \neq \mbox{Request\_L}[\mbox{q}].\mbox{func}$} {\label{pbdc:7}
                $\textbf{Eliminate\_L}(\textbf{StackPop}(\mbox{EliminationStack\_L}), \mbox{q})$\;
            }
            \Else {
                $\textbf{StackPush}(\mbox{EliminationStack\_L}, \mbox{q})$\label{pbdc:1}\;
            }
        }
    }}
    \While{\textcolor{red}{$\textbf{StackEmpty}(\mbox{EliminationStack\_L}) = \FALSE$}}{\label{pbdc:finalexecstart}
        \textcolor{red}{\textbf{int} \mbox{q} $= \textbf{StackPop}(\mbox{EliminationStack\_L})$\label{pbdc:declq}\;}
        $\mbox{ret} = \textbf{apply}(\mbox{Request\_L}[\mbox{q}].\mbox{func})$\label{pbdc:storeret}\;
        \textcolor{red}{\If{$\mbox{ret}$ = $\EMPTY$ \textbf{and} $\mbox{Request\_L}[\mbox{q}].\mbox{func} = \texttt{Dequeue}$} {\label{pbdc:trypoststart}
            $\textbf{CAS}(\&\mbox{ReqFlag}, 0, -1)$\;
            \If{$\mbox{ReqFlag} = -1$} {
                $\mbox{comb} = i$\;
                $\mbox{Request\_R}[\mbox{i}] = (\mbox{MoveSentinel}, \NULL, 1-\mbox{Request\_R}[\mbox{i}].\mbox{activate}, 1)$\label{pbdc:post}\;
                $\mbox{ret} = \mbox{PerformRequest\_R}()$\;
                $\mbox{comb} = -1$\;
                \If{$\mbox{ret} > 0$}{ \label{pbdc:movefail}
                    $\textbf{copy}(\mbox{MemState\_L}[\mbox{ind}], \mbox{tempState})$\;
                    $\mbox{ret} = \textbf{apply}(\mbox{Request\_L}[\mbox{q}].\mbox{func})$\label{pbdc:deq}\;
                }
                \lElse{$\mbox{ret} = \EMPTY$}\label{pbdc:empty}
                $\mbox{ReqFlag} = 0$\;
            }
            \lElse {\textbf{continue}} \label{pbdc:skip}
        }}
        $\mbox{MemState\_L}[\mbox{ind}].\mbox{RetVal}[\mbox{q}] = \mbox{ret}$\label{pbdc:feedret}\;
        $\mbox{MemState\_L}[\mbox{ind}].\mbox{Deactivate}[\mbox{q}] = \mbox{Request\_L}[\mbox{q}].\mbox{activate}$\label{pbdc:setdeac}\;\label{pbdc:finalexecend}
    }
    $\textbf{pwb}(\&\mbox{MemState\_L}[\mbox{ind}])$\label{pbdc:persistinactivestart}\;
    $\textbf{pfence}()$\label{pbdc:persistinactiveend}\;
    $\mbox{LockVal\_L} = \mbox{Lock\_L}$\;
    $\mbox{MIndex\_L} = \mbox{ind}$\label{pbdc:setmindex}\;
    $\textbf{pwb}(\&\mbox{MIndex\_L})$\label{pbdc:persistmindexstart}\;
    $\textbf{psync}()$\;
    $\mbox{Lock\_L} = \mbox{Lock\_L} + 1$\label{pbdc:persistmindexend}\;
    \textcolor{red}{\If{$\mbox{comb} = \mbox{i}$} {\label{pbdc:comb}
        $\mbox{tempState} = \mbox{MemState\_L}[\mbox{MIndex\_L}]$\;
    }}\textcolor{red}{
    \If{$\mbox{Request\_L}[\mbox{i}].\mbox{activate} = \mbox{MemState\_L}[\mbox{MIndex\_L}].\mbox{Deactivate}[\mbox{i}]$} {
        \textcolor{black}{\Return{$\mbox{MemState\_L}[\mbox{MIndex\_L}].\mbox{RetVal}[\mbox{i}]$}}\;
    }
    }
    \textcolor{red}{\lElse{\Return{$\mbox{PerformRequest\_L}()$}}}
    
}
\end{algorithm*}

%% file: source/algorithms/pbelim.tex
\begin{algorithm}[b]
{
\caption{Eliminate\_L - Pseudocode for thread $i$} \label{alg:pbelim}
\DontPrintSemicolon
\SetArgSty{upshape}

{\color{red}
\Fn{Eliminate\_L(\textbf{int} \mbox{p0}, \textbf{int} \mbox{p1}, \textbf{int} \mbox{ind}) $\rightarrow$ \Retval}{
    \If{$\mbox{Request\_L}[\mbox{p0}].\mbox{op} == \texttt{Enqueue}$} {\label{el:0}
        $\mbox{MemState\_L}[\mbox{ind}].\mbox{RetVal}[\mbox{p0}] = \texttt{ENQUEUE\_SUCCESS}$\label{el:1}\;
        $\mbox{MemState\_L}[\mbox{ind}].\mbox{RetVal}[\mbox{p1}] = \mbox{Request\_L}[\mbox{p0}].\mbox{Args}$\label{el:2}\;
    }
    \Else {
        $\mbox{MemState\_L}[\mbox{ind}].\mbox{RetVal}[\mbox{p1}] = \texttt{ENQUEUE\_SUCCESS}$\label{el:3}\;
        $\mbox{MemState\_L}[\mbox{ind}].\mbox{RetVal}[\mbox{p0}] = \mbox{Request\_L}[\mbox{p1}].\mbox{Args}$\label{el:4}\;
    }
    $\mbox{MemState\_L}[\mbox{ind}].\mbox{Deactivate}[\mbox{p0}] = \mbox{Request\_L}[\mbox{p0}].\mbox{activate}$\label{el:5}\;
    $\mbox{MemState\_L}[\mbox{ind}].\mbox{Deactivate}[\mbox{p1}] = \mbox{Request\_L}[\mbox{p1}].\mbox{activate}$\label{el:6}\;
}}}
\end{algorithm}

%% file: source/tex/evaluation.tex
\section{Evaluation} \label{sec:eval}

\subsection{Technical Information}

For our experiments, we used a 48-core machine consisting of $2$ Intel Xeon Gold 5318Y processors
(sockets) with 24 cores each. The machine supports hyperthreading, with 2 virtual cores per
physical core (running 96 threads in total). It is equipped with a 128GB Intel Optane 200 Series
Persistent Memory (DCPMM) and the system is configured in AppDirect mode. We use the
1.9.2 version of the \textit{Persistent Memory Development Kit}~\cite{PMDK-web}, which provides
the \pwbi\ and \psynci\ persistency instructions. The operating system is Ubuntu 24.04.3 LTS and
we use \textit{gcc} v13.3.0.
Threads were bound to the core sockets of the system in a uniform pattern across all experiments.

We executed each experiment 10 times (runs) and display averages. Each run simulates
$2\cdot 10^6$ operations in total, with each of the $n$ threads simulating $2\cdot 10^6/n$
operations. In all experiments, we measure \textit{throughput} (millions of operations per second),
as the number of threads is increasing. To avoid long runs and unrealistically low number of cache
misses~\cite{FK12ppopp,FK11spaa,FK17opodis,MCS91}, we added (in all algorithms we tested) a
small local workload between consecutive executions of \Deque\ operations, implemented as a short
loop of a random number (maximum 64) of dummy iterations~\cite{FK12ppopp,FK11spaa}.

We compare \CombDeque, and its version that does not use elimination (CombDeque-NoElim),
with the following competitors (for which we have been given access to their codes): a) OFDeque,
an Unbounded Obstruction-Free deque from~\cite{OFDQ}, b) the OFDeque version that does not use
elimination (OFDeque-NoElim), c) FCDeque, a deque implementation based on flat
combining~\cite{HIST10}, and d) SGLDeque, which is synchronized using a global test-and-set lock
(see~\cite{OFDQ}). FCDeque and SGLDeque do not utilize the elimination technique by default.
Thus, to guarantee fairness, we incorporated sharded elimination to all algorithms and present
performance for their optimized version as well. We do not present results for the sharded
elimination version of OFDeque because its original customized elimination scheme was faster.

\begin{figure*}
\centering
\begin{tabular}{cc}
  \includegraphics[width=60mm]{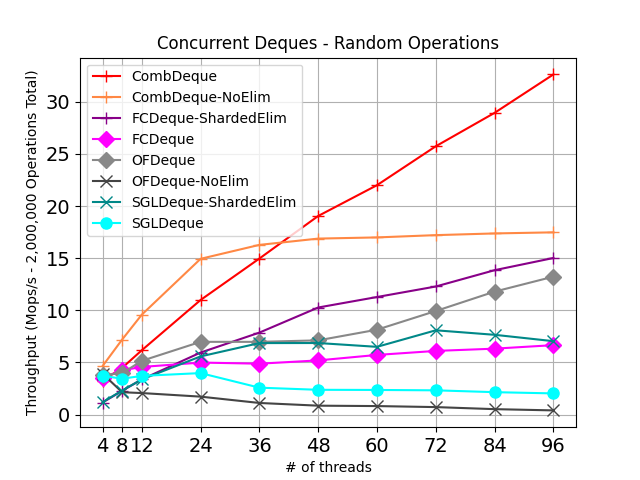}&
  \includegraphics[width=60mm]{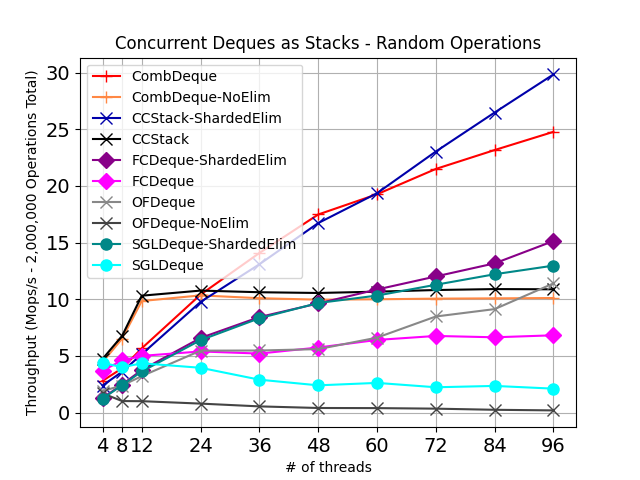}\\
    (a) Throughput of Deques - Random&
    (b) Deques as stacks - Random\\

  \includegraphics[width=60mm]{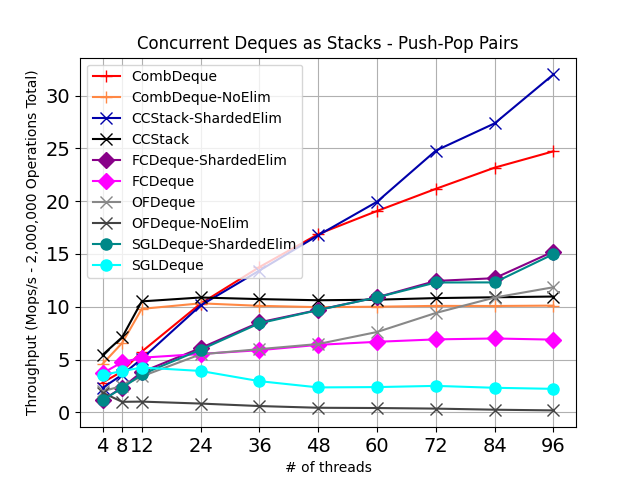}&
  \includegraphics[width=60mm]{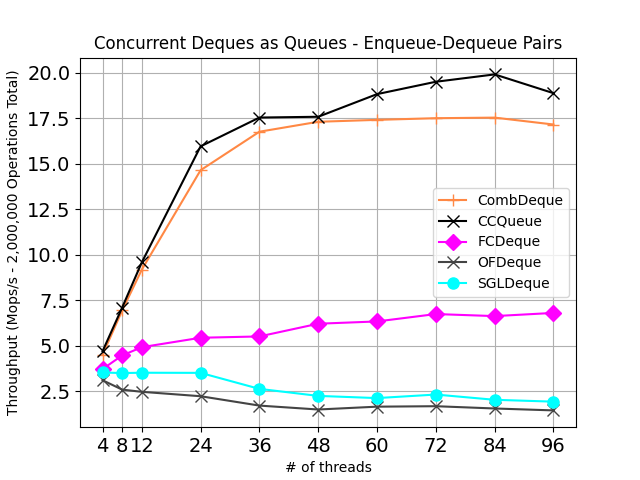}\\
    (c) Deques as stacks - Push-pop pairs&
    (d) Deques as queues - Pairs\\

  \includegraphics[width=60mm]{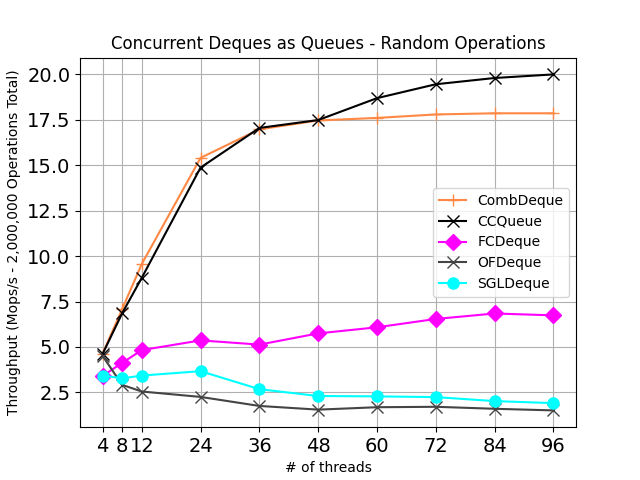}&
  \includegraphics[width=60mm]{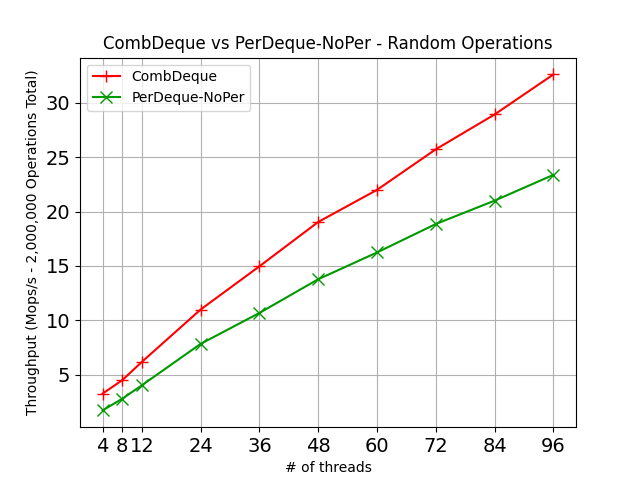}\\
    (e) Deques as queues - Random&
    (f) \PerDequeNoPer\ vs \CombDeque\\

  \includegraphics[width=60mm]{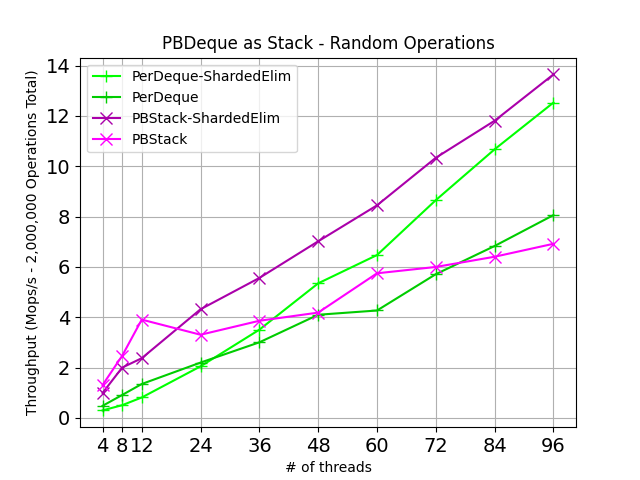}&
  \includegraphics[width=60mm]{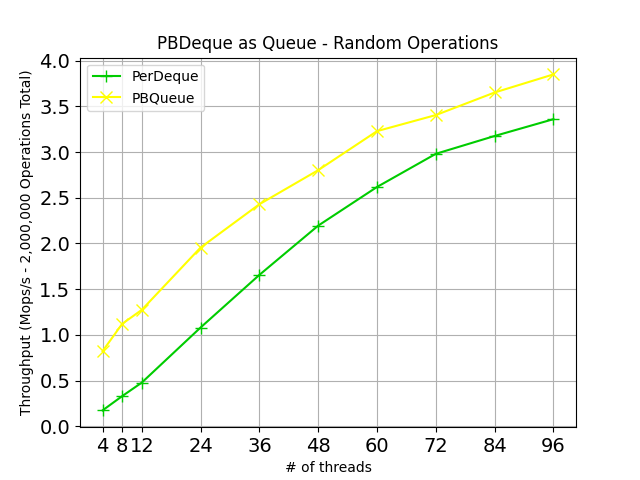}\\
    (g) \PerDeque\ as stack - Random&
    (h) \PerDeque\ as queue - Random \\
\end{tabular}
\caption{Diagrams of our experimental analysis.}
\Description{Eight throughput plots comparing deque, stack, queue, and persistent deque variants across increasing thread counts.}
\label{fig:bench}
\end{figure*}

We measure throughput for all these algorithms, when they are used as a deque, a queue, and
a stack. Below, we discuss our analysis' results, which are illustrated in Figure~\ref{fig:bench}.

\begin{figure*}
\centering
\begin{tabular}{ccc}
  \includegraphics[width=0.33\textwidth]{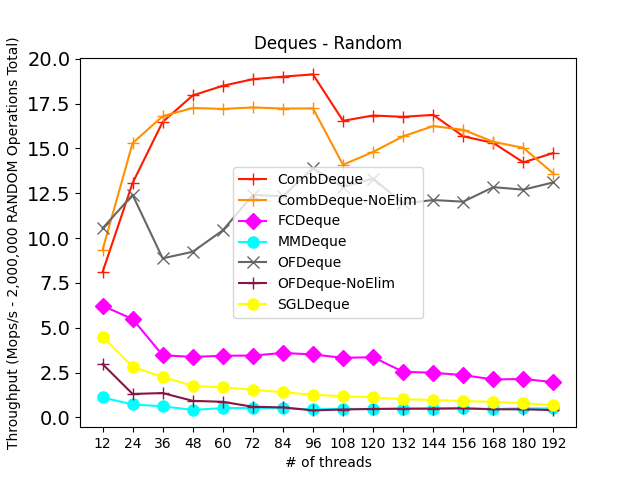}&
  \includegraphics[width=0.33\textwidth]{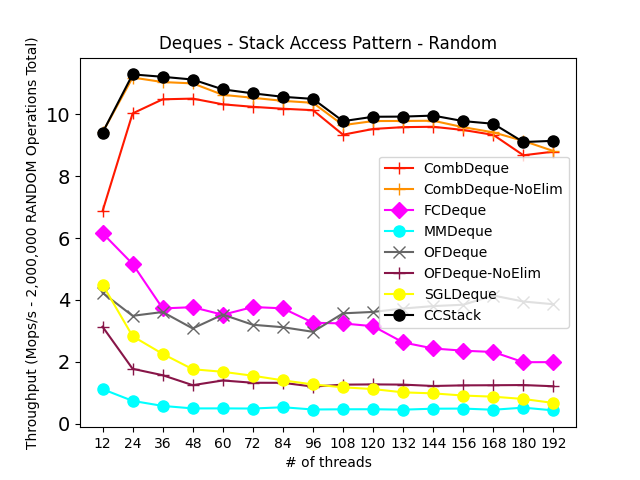}&
  \includegraphics[width=0.33\textwidth]{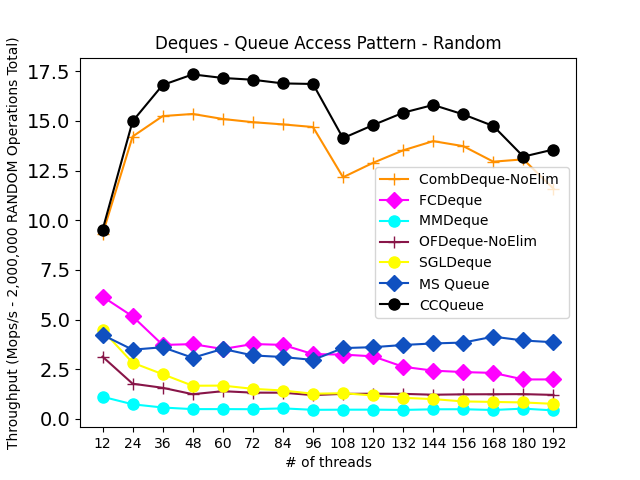}\\
    (a) Deques - Random&
    (b) Deques as stacks - Random&
    (c) Deques as queues - Random\\

  \includegraphics[width=0.33\textwidth]{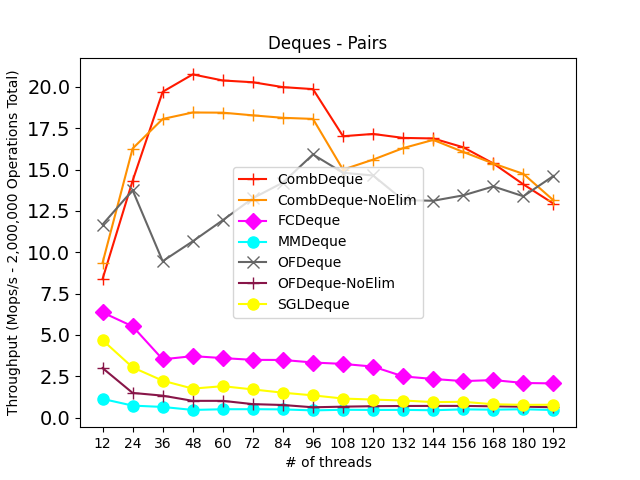}&
  \includegraphics[width=0.33\textwidth]{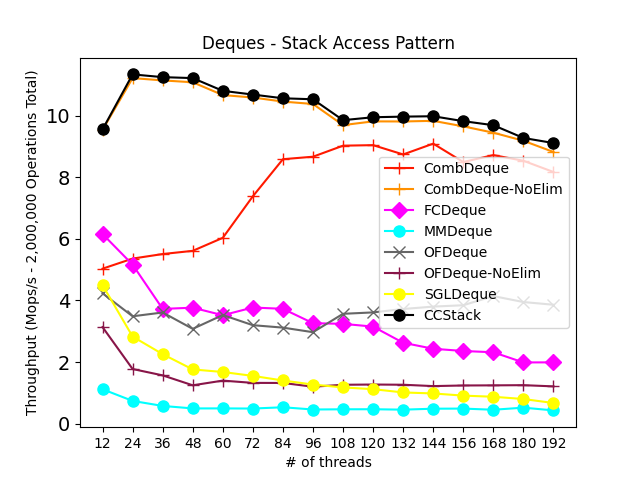}&
  \includegraphics[width=0.33\textwidth]{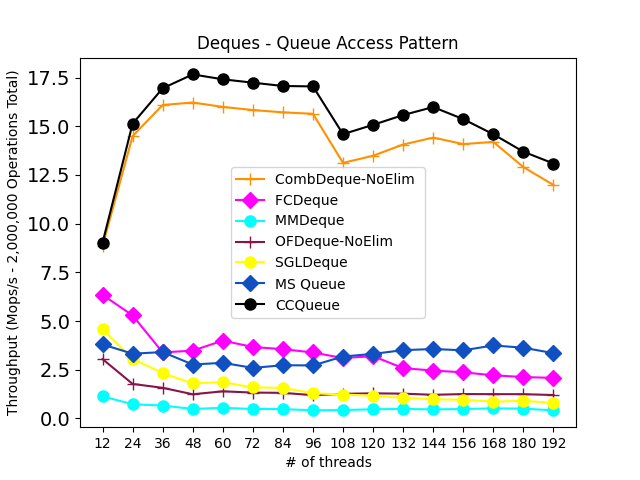}\\
    (d) Deques - Pairs&
    (e) Deques as stacks - Pairs&
    (f) Deques as queues - Pairs\\
\end{tabular}
\caption{Oversubscription experiments for the conventional \Deque\ implementations.}
\Description{Six throughput plots for conventional deque implementations under oversubscription.}
\label{fig:oversub-conv}
\end{figure*}

\begin{figure*}
\centering
\begin{tabular}{cc}
  \includegraphics[width=0.49\textwidth]{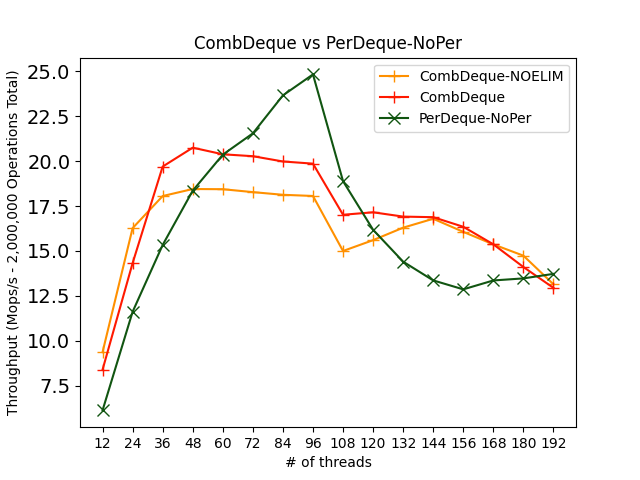}&
  \includegraphics[width=0.49\textwidth]{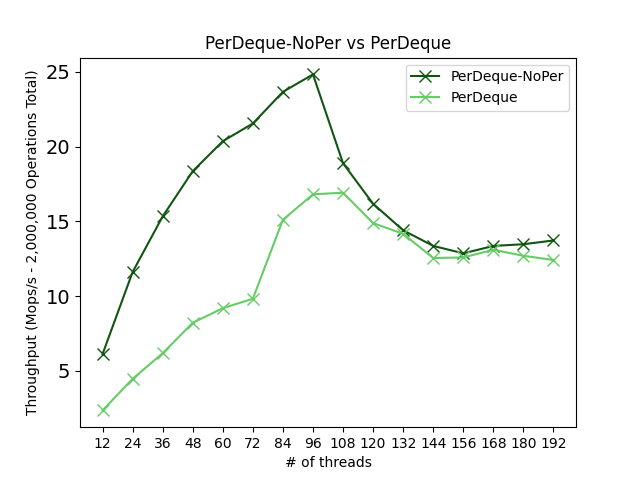}\\
    (a) \PerDequeNoPer\ vs \CombDeque&
    (b) \PerDeque\ vs \PerDequeNoPer\\

  \includegraphics[width=0.49\textwidth]{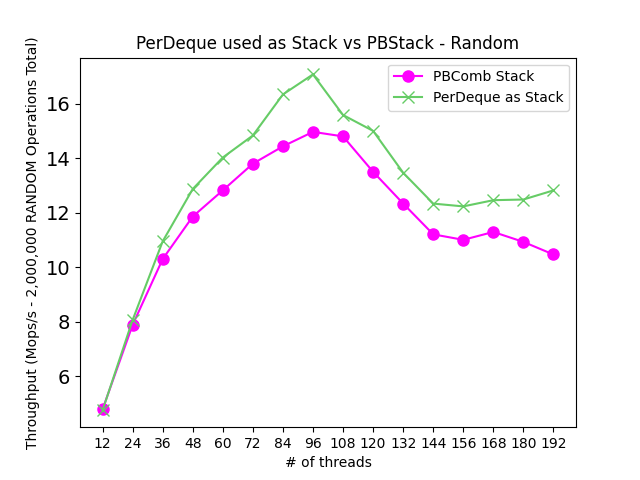}&
  \includegraphics[width=0.49\textwidth]{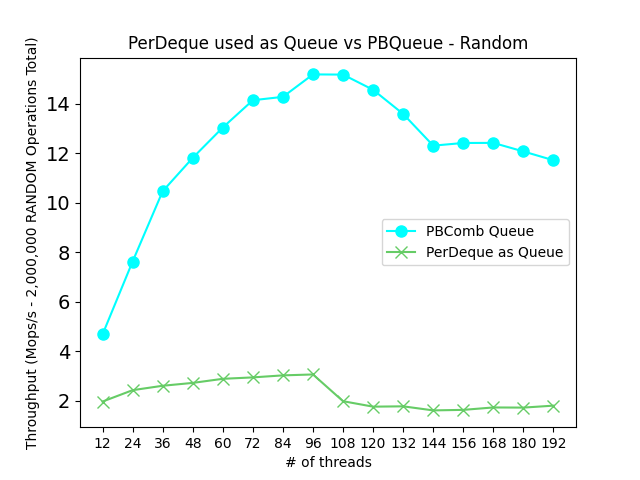}\\
    (c) \PerDeque\ as stack - Random&
    (d) \PerDeque\ as queue - Random\\
\end{tabular}
\caption{Oversubscription experiments for the persistent \Deque\ implementation.}
\Description{Four throughput plots for persistent deque implementations under oversubscription.}
\label{fig:oversub-pers}
\end{figure*}

\subsection{Performance of CombDeque}

In Figure~\ref{fig:bench}a, each thread executes its workload with random operations (starting
from a slightly filled \Deque\ -- the count of initial elements is equal to the thread count). Each
of the four \Deque\ operations, \ELeft, \ERight, \DLeft\ and \DRight\ has a 25\% chance of occurring
for each operation executed by each thread. Consistently with the experimental analysis
in~\cite{OFDQ}, OFDeque has better performance than all other previous algorithms. The figures
show that the performance of \CombDeque\ is much better than that of OFDeque (and all other
competitors). Specifically, \CombDeque\ is more than twice as fast as OFDeque for most thread
counts. Even when discarding elimination, CombDeque-NoElim outperforms OFDeque by at most
200\%, while for 96 threads, it outperforms it by 20\%, and even outperforms FCDeque with
sharded elimination employed.

Figures~\ref{fig:bench}b (random) and~\ref{fig:bench}c (push-pop pairs) illustrate the
performance of the same algorithms, when they are used as stacks, i.e., all threads execute
enqueue and dequeue operations on the same endpoint of the \Deque. We have also included
{\sf CCStack}~\cite{FK12ppopp} in this diagram, the state-of-the-art concurrent stack. The
experimental analysis of {\sf CCStack} in~\cite{FK12ppopp} showed that it has better performance
than that of the following algorithms: a) SimStack, presented in~\cite{FK11spaa}, b) the lock-free
stack from~\cite{SPPTr}, c) a stack that is synchronized by CLH spin locks~\cite{C93,MLH94}, and
d) an implementation that employs flat combining~\cite{HIST10}.

Figure~\ref{fig:bench}b shows that CombDeque-NoElim exhibits similar performance to
{\sf CCStack}, while \CombDeque\ is up to 150\% faster than {\sf CCStack}, and up to 67\% faster
than the fastest \Deque\ competitor optimized with sharded elimination. When {\sf CCStack} is
enriched with sharded elimination, it performs on par with our algorithm. This is because
\CombDeque\ provides the enhanced functionality of both a stack and a queue, while {\sf CCStack}
is heavily optimized based on the poorer semantics of a stack. Figure~\ref{fig:bench}c displays
similar results.

Figures~\ref{fig:bench}d and~\ref{fig:bench}e illustrate the performance of the different
algorithms, when they are used as FIFO queues (i.e., all threads execute enqueue operations from
the same endpoint and dequeue operations from the other endpoint). In this case, no elimination
can be applied, so \CombDeque\ with sharded elimination is not included in these diagrams. We
have also included \CCQueue~\cite{FK12ppopp}, the state-of-the-art combining-based concurrent
queue. The experimental analysis of \CCQueue\ in~\cite{FK12ppopp} showed that it has better
performance than a) MSQueue, the lock-free Queue by Michael and Scott~\cite{MSQUEUE96},
b) the two-locks Queue in~\cite{MSQUEUE96}, and c) the queue implementation based on flat
combining~\cite{HIST10}. These figures show that the performance of \CombDeque\ is competitive
to that of \CCQueue, despite the fact that a \Deque\ has richer functionality than a FIFO queue.
The slightly lower performance of \CombDeque\ is due to the additional complexity of
\CombDeque\ to handle this functionality. Specifically, \CombDeque\ achieves at worst about
87\% of the performance of \CCQueue. This shows the low overhead that \CombDeque\ pays to
implement the additional functionality of a \Deque.

\subsection{Performance of PerDeque}

Figure~\ref{fig:bench}f compares the performance of \CombDeque\ with the non-persistent version
of \PerDeque, called \PerDequeNoPer, where all the persistence instructions have been removed
and all variables and objects have been allocated in DRAM. Both structures seen in this figure
utilize sharded elimination to enhance their performance. Despite that \PerDeque's structures are
optimized with a number of persistence principles in mind~\cite{AB+21,PBC} and that \PerDeque\
has overhead as it has to implement an additional elimination scheme within the combiner code
(discussed in Section~\ref{sec:perimple}), it still achieves 75\% the performance of the sharded
elimination-enhanced \CombDeque.

In Figure~\ref{fig:bench}g, we study the performance of \PerDeque, when used solely as a stack,
comparing it with that of \PBStack, a stack implementation based on \PBComb, provided
in~\cite{PBC}. The figure shows that \PerDeque\ performs rather similarly to \PBStack\ especially
as the thread count increases. The slightly lower throughput can be attributed to the size of the
data being pushed back to persistent memory, as \PerDeque's nodes are larger by 33\% compared to
\PBStack\ and \PBQueue, because those structures are implemented as a singly-linked list, while
\PerDeque\ is implemented as a doubly-linked list. Over the span of 2 million operations, the
extra memory being written back adds up and results in additional overhead.

In Figure~\ref{fig:bench}h, we use \PerDeque\ as a queue. The figure illustrates that the
throughput of \PerDeque\ is lower than that of \PBQueue~\cite{PBC}, the state-of-the-art Queue
based on \PBComb, by approximately 13\%. The reason is the following. By design, a Queue access
pattern is the worst-case scenario for \PerDeque. As all Enqueue operations take place on one
side, the combiner executing the Dequeue operations on the other side will always have to request
a \texttt{SentinelMove}. As explored in Section~\ref{sec:perimple}, this blocks the requesting
combiner until the operation has been completed, halving the parallelism for a specific time frame.
Additionally, the overhead introduced by the size of \PerDeque's nodes is visible against
\PBQueue\ as well, as it is also a singly-linked list. Still, \PerDeque\ provides very good
performance as a persistent data structure, and the overheads it suffers from when compared to
stacks and queues are to be expected from a data structure with such richer semantics as a
\Deque.

\subsection{Oversubscription}

We also ran the experiments with oversubscription, i.e., with a number of software threads that
exceeds the 96 hardware threads of our machine. Figures~\ref{fig:oversub-conv}
and~\ref{fig:oversub-pers} present the corresponding results for the conventional and persistent
settings, respectively. For random and paired \Deque\ workloads
(Figures~\ref{fig:oversub-conv}a and~\ref{fig:oversub-conv}d), \CombDeque\ becomes the
highest-throughput implementation once the thread count is large enough to benefit from
elimination, and it stays ahead until the hardware-thread limit. After the machine is
oversubscribed, the gap to OFDeque narrows. 

For stack-like access patterns (Figures~\ref{fig:oversub-conv}b and~\ref{fig:oversub-conv}e),
the specialized {\sf CCStack} implementation and {\sf CombDeque-NoElim} are the strongest algorithms
under oversubscription. \CombDeque\ still outperforms the general-purpose \Deque\ competitors, but 
it has worse performance than {\sf CCStack} and {\sf CombDeque-NoElim} in certain settings.
This is consistent with oversubscription increasing the cost of waiting and coordination in the
elimination path. For queue-like access patterns (Figures~\ref{fig:oversub-conv}c
and~\ref{fig:oversub-conv}f), \CCQueue\ remains the best implementation, while
{\sf CombDeque-NoElim} tracks it most closely and stays well above the other \Deque\ implementations.

We now look at the persistent experiments in Figure~\ref{fig:oversub-pers}. 
\PerDequeNoPer\ starts below \CombDeque\ in the random \Deque\ workload, but 
it scales faster and has the highest throughput at the hardware-thread limit. 
Beyond 120 threads, the three non-persistent variants converge toward similar throughput
(Figure~\ref{fig:oversub-pers}a). Persistence is costly before oversubscription:
\PerDeque\ trails \PerDequeNoPer\ substantially up to the hardware-thread limit, but the gap
shrinks once the thread count exceeds 120 (Figure~\ref{fig:oversub-pers}b). When used as a stack,
\PerDeque\ performs at least as well as \PBStack\ and is usually faster
(Figure~\ref{fig:oversub-pers}c). When used as a queue, however, \PerDeque\ remains far below
\PBQueue\ (Figure~\ref{fig:oversub-pers}d), which confirms that the queue access pattern is the
least favorable case for its two-combiner design.

%% file: source/tex/related_work.tex
\label{sec:related}

Early research on non-blocking implementations of deques~\cite{AD+00,DF+00,G99} was utilizing
double-word \CAS, which is not provided by hardware. Michael~\cite{M03} was the first to propose 
a lock-free \Deque\ implementation from single-word \CAS, which was based on a doubly-linked list. 
The algorithm employed an anchor object, which stored pointers to each endpoint of the list. 
Each operation attempted to update the anchor object using \CAS, and had to retry if the \CAS\ was failing. 
This behavior of having all threads repeatedly executing \CAS\ to update a shared pointer
results in high overhead. Sundell and Tsigas~\cite{ST05} also presented a lock-free \Deque\ implementation
from single-word \CAS, which however, suffers from the same \CAS\ retry problem.
Dodds {\em et al.}~\cite{DH+15} presented a \Deque\ implementation which has better throughput but higher latency.

Simpler solutions, which are obstruction-free~\cite{HLM03}, appear in~\cite{HLM03,OFDQ}. 
The \Deque\ in~\cite{HLM03} is array-based, thus of limited capacity. 
Graichen {\em et al.}~\cite{OFDQ} builds upon it to come up with OFDQ, which 
uses a doubly-linked list of these array-based {\Deque}s to get a dynamic unbounded 
algorithm (of unlimited capacity).
From a more theoretical perspective, Asbell and Ruppert, presented in~\cite{AR24},
a concurrent \Deque, for which the amortized complexity of each operation is polylogarithmic.

To the best of our knowledge, \PerDeque\ is the first specialized persistent \Deque\ implementation. 
\PBComb~\cite{PBC} is a persistent universal construction, which exhibits high performance when
implementing persistent data structures with a few points of synchronization, such as stacks,
queues, {\Deque}s, etc.
The experimental analysis in~\cite{PBC} shows that \PBComb\ outperforms many other
universal constructions, 
including
\OneFile~\cite{RC+19}, \CXPUC~\cite{CFP20eurosys}, \CXPTM~\cite{CFP20eurosys}, and \RedoOpt~\cite{CFP20eurosys}.
These algorithms are all durably linearizable.

%% file: source/tex/conclusion.tex
\section{Conclusions}


We presented \CombDeque, a highly-efficient implementation of a concurrent double-ended queue
which demonstrates how software combining can be effectively used to
achieve high parallelism when designing deques. 
Experiments show that \CombDeque\ exhibits high performance benefits in comparison to many previous
state-of-the-art algorithms. In particular, it is up to 3 times faster than OFDeque, the 
previously best-performing concurrent double-ended queue implementation. 
For settings with non-volatile memories, we presented \PerDeque, which can recover the \Deque's state after failures. 
Experiments show that \PerDeque\ achieves nearly on-par performance with state-of-the-art persistent stack and queue implementations.


%% file: source/tex/supplemental.tex
\section{Supplemental Material}

\subsection{\CCSynch} \label{sec:ccs}
 
\CCSynch\ provides a singly linked list to the threads to store their requests. This list also 
implements a queue lock, used to choose which thread will become the combiner. 
The last node of the request list is always a dummy node.
Initially, the list contains just the dummy node, and \texttt{Tail} points to this node.
Each node (lines~\ref{ccnode_start}-\ref{ccnode_end}) contains: \textbf{(a)} A pointer \textit{req} to a function containing
the code of the synchronization request to execute in mutual exclusion, 
\textbf{(b)} A field ret where the return value for the synchronization request
will be stored, \textbf{(c)} A pointer \textit{next} to the next element of the list,
and \textbf{(d)} two bits, \textit{wait} and \textit{complete}
which are used for synchronization purposes as discussed later on.

Initially, the dummy node in the list has both the \textit{wait} and
\textit{complete} fields equal to \FALSE.
To execute a request, each thread \textit{p} appends a node (with
completed = FALSE and wait = TRUE) into the list (lines~\ref{ccsynch_insert_start}-\ref{ccsynch_insert_end}). It does so by
executing an atomic Swap operation to atomically read the current
value of Tail and change it to point to its node (line~\ref{ccsynch_insert_end}). The thread then
records information about its operation in the node that was pointed
by the pointer it read in the Swap object, which was the previously
last node of the list (lines~\ref{ccsynch_prev_last}-\ref{ccsynch_prev_last_end}).
This node is now the thread's assigned node. Thread \textit{p}
appropriately sets the \textit{req} field of its assigned node and sets the
\textit{next} pointer to point to the node that \textit{p} appended in the list.
Then it performs local spinning until the \textit{wait} field of its assigned
node becomes \FALSE (line~\ref{ccse:0}).

The \ELeft\ and \DLeft\ operations of \CombDeque\ simply call an instance of \CCSynchElim\ 
with the appropriate parameters, a pointer to the function \CELeft\
or \CDLeft\ that the combiner has to invoke to apply an \ELeft\ or a \DLeft\ request,
and a key in case of \ELeft, or $\bot$ in case of \DLeft. 
Specifically, the functions \CELeft, \CDLeft\ are invoked by \CCSynchElim\ in line~\ref{ccse:execop}
to apply \ELeft\ and \DLeft, respectively.

A thread that sees both the wait and
completed bits of its assigned node to be \FALSE becomes the combiner (lines~\ref{ccse:combstart}-\ref{ccse:combend}). It starts by serving its own request in the list and then
it follows the \textit{next} pointers in the list to serve requests
of other threads (lines~\ref{ccse:combstart}-\ref{ccse:elimphaseend}). 
When a combiner serves a request from the list, it first sets the completed bit
of the corresponding node to \TRUE (line~\ref{ccse:completed}), and then it also sets the wait bit to \FALSE (line~\ref{ccse:wait}).
A combiner serves $h$ requests (lines~\ref{ccse:combstart}-\ref{ccse:hincr}), where $h$ is a
threshold, and then leaves the system by setting both bits of the next
node to the last node it served to \FALSE, signaling the thread that
has been assigned this node to become the combiner. If a combiner arrives at
the end of the request list, it sets both bits of the last node of the list
to \FALSE, thus re-initiating the system to its initial configuration.

\input{algorithms/ccsynch_elimination}
\onecolumn
\enlargethispage{6pt}
\input{algorithms/ccsynch_algo}
\twocolumn

%% file: source/algorithms/ccsynch_elimination.tex
\begin{algorithm}
{
\caption{Elimination in \CCSynch} \label{alg:el}
\DontPrintSemicolon
\SetArgSty{upshape}
\Fn{Eliminate(\textbf{CCNode} *\mbox{a}, \textbf{CCNode} *\mbox{b})}{

    \If{\mbox{a}$\rightarrow$req$\rightarrow$op $=$
    \{EnqueueLeft \textbf{or} EnqueueRight\}} {
        \mbox{b}$\rightarrow$ret $=$ \mbox{a}$\rightarrow$req
        $\rightarrow$arg\label{selim:0}\;
        \mbox{b}$\rightarrow$completed $=$ \textbf{true}\;
        \mbox{a}$\rightarrow$ret $=$ \texttt{ENQUEUE\_SUCCESS}\;
        \mbox{a}$\rightarrow$completed $=$ \textbf{true}\;
        \mbox{a}$\rightarrow$wait $=$ \textbf{false}\;
        \mbox{b}$\rightarrow$wait $=$ \textbf{false}\label{selim:1}\;
    }
    \Else{
        \mbox{a}$\rightarrow$ret $=$ \mbox{b}$\rightarrow$req
        $\rightarrow$arg\label{selim:2}\;
        \mbox{a}$\rightarrow$completed $=$ \textbf{true}\;
        \mbox{b}$\rightarrow$ret $=$ \texttt{ENQUEUE\_SUCCESS}\;
        \mbox{b}$\rightarrow$completed $=$ \textbf{true}\;
        \mbox{b}$\rightarrow$wait $=$ \textbf{false}\;
        \mbox{a}$\rightarrow$wait $=$ \textbf{false}\label{selim:3}\;
    }
}
}
\end{algorithm}

%% file: source/algorithms/ccsynch_algo.tex
\begin{algorithm}
{
\caption{\CombDeque's ops \& \CCSynchElim} \label{alg:elccsynch}
\DontPrintSemicolon
\SetArgSty{upshape}
\SetInd{0.2em}{0.5em}
 \Struct{CCNode}{\label{ccnode_start}
     \FBopType{op}\;
     \Retval{ret}\;
     \Bool{wait, completed}\;
     \CCNode{*next}\;\label{ccnode_end}
 }

 \com{Initially Tail is a pointer to a dummy node with value
 $\langle \bot,\; \bot,\; \FALSE,\; \FALSE,\; \nil \rangle$}\;
 \textbf{shared} \CCNode{*Tail}\;

 \com{The variable below is a private variable for each thread $i$.}\;
 \textbf{private} \CCNode{*$node_i$}\;
\Fn{EnqueueLeft(\textbf{int} \mbox{x}) $\rightarrow$ \Retval}{
    \Return{CC-Synch-Elim(\texttt{EnqueueLeft}, $x$)}
}

\Fn{DequeueLeft() $\rightarrow$ \Retval}{
    \Return{CC-Synch-Elim(\texttt{DequeueLeft}, $\bot$)}
}

\textbf{private Stack} localStack\; 
\Fn{CC-Synch-Elim(\texttt{Func} $\mbox{op}$, \Obj{x}) $\rightarrow$ \Retval}{
    \CCNode{*nextNode, *curNode, *tmpNode, *tmpNodeNext}\;
    \textbf{int} $\mbox{counter} = 0$\;
    $\mbox{nextNode} = \var{node}_i$\;\label{ccsynch_insert_start}
    $\mbox{nextNode}\rightarrow\mbox{next}=\nil$\;
    $\mbox{nextNode}\rightarrow\mbox{wait} = \TRUE$\;
    $\mbox{nextNode}\rightarrow\mbox{completed} = \FALSE$\;
    $\mbox{curNode} = \texttt{Swap}(\mbox{Tail, nextNode})$\;\label{ccsynch_insert_end}
    $\mbox{curNode}\rightarrow\mbox{req}\rightarrow\mbox{op} = \mbox{op}$\;\label{ccsynch_prev_last}
    $\mbox{curNode}\rightarrow\mbox{req}\rightarrow\mbox{value} = x$\;
    $\mbox{curNode}\rightarrow\mbox{next} = \mbox{nextNode}$\;\label{ccsynch_prev_last_end}
    $\var{node}_i = \mbox{curNode}$\;
    \lWhile{$\mbox{curNode}\rightarrow\mbox{wait}\;\texttt{==}\;\TRUE$}{nop}\label{ccse:0}
    \lIf{$\mbox{curNode}\rightarrow\mbox{completed}\;\texttt{==}\;\TRUE$}{
        \Return{$\mbox{curNode}\rightarrow\mbox{ret}$}}
    $\mbox{tmpNode} = \mbox{curNode}$\;
    \While{$\mbox{tmpNode}\rightarrow\mbox{next}\neq\nil\;\textbf{AND}\;\var{counter}<h$}{\label{ccse:combstart}
        $\var{counter}=\var{counter} + 1$\;\label{ccse:hincr}
        $\mbox{tmpNodeNext} = \mbox{tmpNode}\rightarrow\mbox{next}$\;\label{ccse:elimphaseend}
        \lIf{\textcolor{red}{localStack is empty}}{\textcolor{red}{push tmpNode to localStack}}
        \Else{\textcolor{red}{
            $\mbox{topNode}=\textbf{top}(\mbox{localStack})$\;
            \If{$\mbox{topNode}\rightarrow\mbox{op}\neq\mbox{tempNode}\rightarrow\mbox{op}$}
            {\textbf{Eliminate}(tmpNode, \textbf{pop}(\mbox{localStack}))\;}
            \lElse{push tmpNode to localStack}
        }}
        \textcolor{red}{$\mbox{tmpNode} = \mbox{tmpNodeNext}$}\;
    }
    \While{\textcolor{red}{localStack is not empty}}{
        \textcolor{red}{$\mbox{topNode} = \mbox{pop(localStack)}$}\;
        $\mbox{topNode}\rightarrow \mbox{ret} = \textbf{apply}(\mbox{topNode}\rightarrow \mbox{req}\rightarrow \mbox{op})$\label{ccse:execop}\;
        $\mbox{topNode}\rightarrow\mbox{completed} = \TRUE$\;\label{ccse:completed}
        $\mbox{topNode}\rightarrow\mbox{wait} = \FALSE$\;\label{ccse:wait}
    }
    $\mbox{tmpNode}\rightarrow\mbox{wait} = \FALSE$\;
    \Return{$\mbox{curNode}\rightarrow\mbox{ret}$}\label{ccse:combend}
}
}
\end{algorithm}

%% file: main.bbl

\begin{thebibliography}{35}


\ifx \showCODEN    \undefined \def \showCODEN     #1{\unskip}     \fi
\ifx \showDOI      \undefined \def \showDOI       #1{#1}\fi
\ifx \showISBNx    \undefined \def \showISBNx     #1{\unskip}     \fi
\ifx \showISBNxiii \undefined \def \showISBNxiii  #1{\unskip}     \fi
\ifx \showISSN     \undefined \def \showISSN      #1{\unskip}     \fi
\ifx \showLCCN     \undefined \def \showLCCN      #1{\unskip}     \fi
\ifx \shownote     \undefined \def \shownote      #1{#1}          \fi
\ifx \showarticletitle \undefined \def \showarticletitle #1{#1}   \fi
\ifx \showURL      \undefined \def \showURL       {\relax}        \fi
\providecommand\bibfield[2]{#2}
\providecommand\bibinfo[2]{#2}
\providecommand\natexlab[1]{#1}
\providecommand\showeprint[2][]{arXiv:#2}

\bibitem[Agesen et~al\mbox{.}(2000)]%
        {AD+00}
\bibfield{author}{\bibinfo{person}{Ole Agesen}, \bibinfo{person}{David~L.
  Detlefs}, \bibinfo{person}{Christine~H. Flood}, \bibinfo{person}{Alexander~T.
  Garthwaite}, \bibinfo{person}{Paul~A. Martin}, \bibinfo{person}{Nir~N.
  Shavit}, {and} \bibinfo{person}{Guy~L. Steele}.}
  \bibinfo{year}{2000}\natexlab{}.
\newblock \showarticletitle{DCAS-based concurrent deques}. In
  \bibinfo{booktitle}{\emph{Proceedings of the Twelfth Annual ACM Symposium on
  Parallel Algorithms and Architectures}} (Bar Harbor, Maine, USA)
  \emph{(\bibinfo{series}{SPAA '00})}. \bibinfo{publisher}{Association for
  Computing Machinery}, \bibinfo{address}{New York, NY, USA},
  \bibinfo{pages}{137--146}.
\newblock
\showISBNx{1581131852}
\urldef\tempurl%
\url{https://doi.org/10.1145/341800.341817}
\showDOI{\tempurl}


\bibitem[Asbell and Ruppert(2024)]%
        {AR24}
\bibfield{author}{\bibinfo{person}{Shalom~M. Asbell} {and}
  \bibinfo{person}{Eric Ruppert}.} \bibinfo{year}{2024}\natexlab{}.
\newblock \showarticletitle{{A Wait-Free Deque With Polylogarithmic Step
  Complexity}}. In \bibinfo{booktitle}{\emph{27th International Conference on
  Principles of Distributed Systems (OPODIS 2023)}}
  \emph{(\bibinfo{series}{Leibniz International Proceedings in Informatics
  (LIPIcs)}, Vol.~\bibinfo{volume}{286})},
  \bibfield{editor}{\bibinfo{person}{Alysson Bessani}, \bibinfo{person}{Xavier
  D\'{e}fago}, \bibinfo{person}{Junya Nakamura}, \bibinfo{person}{Koichi Wada},
  {and} \bibinfo{person}{Yukiko Yamauchi}} (Eds.). \bibinfo{publisher}{Schloss
  Dagstuhl -- Leibniz-Zentrum f{\"u}r Informatik}, \bibinfo{address}{Dagstuhl,
  Germany}, \bibinfo{pages}{17:1--17:22}.
\newblock
\showISBNx{978-3-95977-308-9}
\showISSN{1868-8969}
\urldef\tempurl%
\url{https://doi.org/10.4230/LIPIcs.OPODIS.2023.17}
\showDOI{\tempurl}


\bibitem[Attiya et~al\mbox{.}(2021)]%
        {AB+21}
\bibfield{author}{\bibinfo{person}{Hagit Attiya}, \bibinfo{person}{Ohad
  Ben-Baruch}, \bibinfo{person}{Panagiota Fatourou}, \bibinfo{person}{Danny
  Hendler}, {and} \bibinfo{person}{Eleftherios Kosmas}.}
  \bibinfo{year}{2021}\natexlab{}.
\newblock \showarticletitle{Tracking in Order to Recover - Detectable Recovery
  of Lock-Free Data Structures}. In \bibinfo{booktitle}{\emph{12th Annual
  Non-Volatile Memories Workshop}} (Virtual Event, USA)
  \emph{(\bibinfo{series}{NVMW '21})}. \bibinfo{numpages}{2}~pages.
\newblock
\urldef\tempurl%
\url{https://doi.org/10.1145/3350755.3400257}
\showURL{%
\tempurl}


\bibitem[Beadle et~al\mbox{.}(2020)]%
        {BC+20}
\bibfield{author}{\bibinfo{person}{H.~Alan Beadle}, \bibinfo{person}{Wentao
  Cai}, \bibinfo{person}{Haosen Wen}, {and} \bibinfo{person}{Michael~L.
  Scott}.} \bibinfo{year}{2020}\natexlab{}.
\newblock \showarticletitle{Nonblocking Persistent Software Transactional
  Memory}. In \bibinfo{booktitle}{\emph{Proceedings of the 25th ACM SIGPLAN
  Symposium on Principles and Practice of Parallel Programming}} (San Diego,
  California) \emph{(\bibinfo{series}{PPoPP '20})}.
  \bibinfo{publisher}{Association for Computing Machinery},
  \bibinfo{address}{New York, NY, USA}, \bibinfo{pages}{429--430}.
\newblock
\showISBNx{9781450368186}
\urldef\tempurl%
\url{https://doi.org/10.1145/3332466.3374506}
\showURL{%
\tempurl}


\bibitem[Chakrabarti et~al\mbox{.}(2014)]%
        {CD+14-I}
\bibfield{author}{\bibinfo{person}{Dhruva~R. Chakrabarti},
  \bibinfo{person}{Hans-J. Boehm}, {and} \bibinfo{person}{Kumud Bhandari}.}
  \bibinfo{year}{2014}\natexlab{}.
\newblock \showarticletitle{Atlas: Leveraging Locks for Non-Volatile Memory
  Consistency}.
\newblock \bibinfo{journal}{\emph{SIGPLAN Not.}} \bibinfo{volume}{49},
  \bibinfo{number}{10} (\bibinfo{date}{Oct.} \bibinfo{year}{2014}),
  \bibinfo{pages}{433--452}.
\newblock
\showISSN{0362-1340}
\urldef\tempurl%
\url{https://doi.org/10.1145/2714064.2660224}
\showURL{%
\tempurl}


\bibitem[Coburn et~al\mbox{.}(2011)]%
        {CC+11-I}
\bibfield{author}{\bibinfo{person}{Joel Coburn}, \bibinfo{person}{Adrian~M.
  Caulfield}, \bibinfo{person}{Ameen Akel}, \bibinfo{person}{Laura~M. Grupp},
  \bibinfo{person}{Rajesh~K. Gupta}, \bibinfo{person}{Ranjit Jhala}, {and}
  \bibinfo{person}{Steven Swanson}.} \bibinfo{year}{2011}\natexlab{}.
\newblock \showarticletitle{NV-Heaps: Making Persistent Objects Fast and Safe
  with next-Generation, Non-Volatile Memories}.
\newblock \bibinfo{journal}{\emph{SIGARCH Comput. Archit. News}}
  \bibinfo{volume}{39}, \bibinfo{number}{1} (\bibinfo{date}{March}
  \bibinfo{year}{2011}), \bibinfo{pages}{105--118}.
\newblock
\showISSN{0163-5964}
\urldef\tempurl%
\url{https://doi.org/10.1145/1961295.1950380}
\showURL{%
\tempurl}


\bibitem[Correia et~al\mbox{.}(2020)]%
        {CFP20eurosys}
\bibfield{author}{\bibinfo{person}{Andreia Correia}, \bibinfo{person}{Pascal
  Felber}, {and} \bibinfo{person}{Pedro Ramalhete}.}
  \bibinfo{year}{2020}\natexlab{}.
\newblock \showarticletitle{Persistent Memory and the Rise of Universal
  Constructions}. In \bibinfo{booktitle}{\emph{Proceedings of the Fifteenth
  European Conference on Computer Systems}} (Heraklion, Greece)
  \emph{(\bibinfo{series}{EuroSys '20})}. \bibinfo{publisher}{Association for
  Computing Machinery}, \bibinfo{address}{New York, NY, USA}, Article
  \bibinfo{articleno}{5}, \bibinfo{numpages}{15}~pages.
\newblock
\showISBNx{9781450368827}
\urldef\tempurl%
\url{https://doi.org/10.1145/3342195.3387515}
\showURL{%
\tempurl}


\bibitem[Craig(1993)]%
        {C93}
\bibfield{author}{\bibinfo{person}{Travis~S. Craig}.}
  \bibinfo{year}{1993}\natexlab{}.
\newblock \bibinfo{booktitle}{\emph{{Building FIFO and priority-queueing spin
  locks from atomic swap}}}.
\newblock \bibinfo{type}{Technical Report} TR 93-02-02.
  \bibinfo{institution}{Department of Computer Science, University of
  Washington}.
\newblock


\bibitem[Detlefs et~al\mbox{.}(2000)]%
        {DF+00}
\bibfield{author}{\bibinfo{person}{David~L. Detlefs},
  \bibinfo{person}{Christine~H. Flood}, \bibinfo{person}{Alexander~T.
  Garthwaite}, \bibinfo{person}{Paul~A. Martin}, \bibinfo{person}{Nir~N.
  Shavit}, {and} \bibinfo{person}{Guy~L. Steele}.}
  \bibinfo{year}{2000}\natexlab{}.
\newblock \showarticletitle{Even Better DCAS-Based Concurrent Deques}. In
  \bibinfo{booktitle}{\emph{Distributed Computing}},
  \bibfield{editor}{\bibinfo{person}{Maurice Herlihy}} (Ed.).
  \bibinfo{publisher}{Springer Berlin Heidelberg}, \bibinfo{address}{Berlin,
  Heidelberg}, \bibinfo{pages}{59--73}.
\newblock
\showISBNx{978-3-540-40026-4}


\bibitem[Dodds et~al\mbox{.}(2015)]%
        {DH+15}
\bibfield{author}{\bibinfo{person}{Mike Dodds}, \bibinfo{person}{Andreas Haas},
  {and} \bibinfo{person}{Christoph~M. Kirsch}.}
  \bibinfo{year}{2015}\natexlab{}.
\newblock \showarticletitle{A Scalable, Correct Time-Stamped Stack}. In
  \bibinfo{booktitle}{\emph{Proceedings of the 42nd Annual ACM SIGPLAN-SIGACT
  Symposium on Principles of Programming Languages}} (Mumbai, India)
  \emph{(\bibinfo{series}{POPL '15})}. \bibinfo{publisher}{Association for
  Computing Machinery}, \bibinfo{address}{New York, NY, USA},
  \bibinfo{pages}{233--246}.
\newblock
\showISBNx{9781450333009}
\urldef\tempurl%
\url{https://doi.org/10.1145/2676726.2676963}
\showDOI{\tempurl}


\bibitem[Fatourou and Kallimanis(2011)]%
        {FK11spaa}
\bibfield{author}{\bibinfo{person}{Panagiota Fatourou} {and}
  \bibinfo{person}{Nikolaos~D. Kallimanis}.} \bibinfo{year}{2011}\natexlab{}.
\newblock \showarticletitle{A Highly-Efficient Wait-Free Universal
  Construction}. In \bibinfo{booktitle}{\emph{Proceedings of the Twenty-Third
  Annual ACM Symposium on Parallelism in Algorithms and Architectures}} (San
  Jose, California, USA) \emph{(\bibinfo{series}{SPAA '11})}.
  \bibinfo{publisher}{Association for Computing Machinery},
  \bibinfo{address}{New York, NY, USA}, \bibinfo{pages}{325--334}.
\newblock
\showISBNx{9781450307437}
\urldef\tempurl%
\url{https://doi.org/10.1145/1989493.1989549}
\showURL{%
\tempurl}


\bibitem[Fatourou and Kallimanis(2012)]%
        {FK12ppopp}
\bibfield{author}{\bibinfo{person}{Panagiota Fatourou} {and}
  \bibinfo{person}{Nikolaos~D. Kallimanis}.} \bibinfo{year}{2012}\natexlab{}.
\newblock \showarticletitle{Revisiting the Combining Synchronization
  Technique}. In \bibinfo{booktitle}{\emph{Proceedings of the 17th ACM SIGPLAN
  Symposium on Principles and Practice of Parallel Programming}} (New Orleans,
  Louisiana, USA) \emph{(\bibinfo{series}{PPoPP '12})}.
  \bibinfo{publisher}{Association for Computing Machinery},
  \bibinfo{address}{New York, NY, USA}, \bibinfo{pages}{257--626}.
\newblock
\showISBNx{9781450311601}
\urldef\tempurl%
\url{https://doi.org/10.1145/2145816.2145849}
\showURL{%
\tempurl}


\bibitem[Fatourou and Kallimanis(2018)]%
        {FK17opodis}
\bibfield{author}{\bibinfo{person}{Panagiota Fatourou} {and}
  \bibinfo{person}{Nikolaos~D Kallimanis}.} \bibinfo{year}{2018}\natexlab{}.
\newblock \showarticletitle{Lock Oscillation: Boosting the Performance of
  Concurrent Data Structures}. In \bibinfo{booktitle}{\emph{21st International
  Conference on Principles of Distributed Systems (OPODIS 2017)}}. Schloss
  Dagstuhl-Leibniz-Zentrum fuer Informatik.
\newblock


\bibitem[Fatourou et~al\mbox{.}(2022)]%
        {PBC}
\bibfield{author}{\bibinfo{person}{Panagiota Fatourou},
  \bibinfo{person}{Nikolaos~D Kallimanis}, {and} \bibinfo{person}{Eleftherios
  Kosmas}.} \bibinfo{year}{2022}\natexlab{}.
\newblock \showarticletitle{The performance power of software combining in
  persistence}. In \bibinfo{booktitle}{\emph{Proceedings of the 27th ACM
  SIGPLAN Symposium on Principles and Practice of Parallel Programming}}.
  \bibinfo{pages}{337--352}.
\newblock


\bibitem[Graichen et~al\mbox{.}(2016)]%
        {OFDQ}
\bibfield{author}{\bibinfo{person}{Matthew Graichen}, \bibinfo{person}{Joseph
  Izraelevitz}, {and} \bibinfo{person}{Michael~L Scott}.}
  \bibinfo{year}{2016}\natexlab{}.
\newblock \showarticletitle{An unbounded nonblocking double-ended queue}. In
  \bibinfo{booktitle}{\emph{2016 45th International Conference on Parallel
  Processing (ICPP)}}. IEEE, \bibinfo{pages}{217--226}.
\newblock


\bibitem[Greenwald(1999)]%
        {G99}
\bibfield{author}{\bibinfo{person}{Michael~Barry Greenwald}.}
  \bibinfo{year}{1999}\natexlab{}.
\newblock \emph{\bibinfo{title}{Nonblocking synchronization and system
  design}}.
\newblock \bibinfo{thesistype}{Ph.\,D. Dissertation}.
  \bibinfo{address}{Stanford, CA, USA}.
\newblock Advisor(s) Cheriton, David R.
\newblock
\showISBNx{0599615001}
\newblock
\shownote{AAI9958109}.


\bibitem[Hendler et~al\mbox{.}(2010)]%
        {HIST10}
\bibfield{author}{\bibinfo{person}{Danny Hendler}, \bibinfo{person}{Itai
  Incze}, \bibinfo{person}{Nir Shavit}, {and} \bibinfo{person}{Moran Tzafrir}.}
  \bibinfo{year}{2010}\natexlab{}.
\newblock \showarticletitle{Flat combining and the synchronization-parallelism
  tradeoff}. In \bibinfo{booktitle}{\emph{Proceedings of the twenty-second
  annual ACM symposium on Parallelism in algorithms and architectures}}.
  \bibinfo{pages}{355--364}.
\newblock


\bibitem[Herlihy et~al\mbox{.}(2003)]%
        {HLM03}
\bibfield{author}{\bibinfo{person}{Maurice Herlihy}, \bibinfo{person}{Victor
  Luchangco}, {and} \bibinfo{person}{Mark Moir}.}
  \bibinfo{year}{2003}\natexlab{}.
\newblock \showarticletitle{Obstruction-Free Synchronization: Double-Ended
  Queues as an Example}. In \bibinfo{booktitle}{\emph{Proceedings of the 23rd
  International Conference on Distributed Computing Systems}}
  \emph{(\bibinfo{series}{ICDCS '03})}. \bibinfo{publisher}{IEEE Computer
  Society}, \bibinfo{address}{USA}, \bibinfo{pages}{522}.
\newblock
\showISBNx{0769519202}


\bibitem[Herlihy et~al\mbox{.}(2012)]%
        {HSLS21}
\bibfield{author}{\bibinfo{person}{Maurice Herlihy}, \bibinfo{person}{Nir
  Shavit}, \bibinfo{person}{Victor Luchangco}, {and} \bibinfo{person}{Michael
  Spear}.} \bibinfo{year}{2012}\natexlab{}.
\newblock \bibinfo{booktitle}{\emph{The Art of Multiprocessor Programming}
  (\bibinfo{edition}{1st} ed.)}.
\newblock \bibinfo{publisher}{Morgan Kaufmann}.
\newblock


\bibitem[Izraelevitz et~al\mbox{.}(2016a)]%
        {IKK16}
\bibfield{author}{\bibinfo{person}{Joseph Izraelevitz},
  \bibinfo{person}{Terence Kelly}, {and} \bibinfo{person}{Aasheesh Kolli}.}
  \bibinfo{year}{2016}\natexlab{a}.
\newblock \showarticletitle{Failure-Atomic Persistent Memory Updates via JUSTDO
  Logging}.
\newblock \bibinfo{journal}{\emph{SIGPLAN Not.}} \bibinfo{volume}{51},
  \bibinfo{number}{4} (\bibinfo{date}{March} \bibinfo{year}{2016}),
  \bibinfo{pages}{427--442}.
\newblock
\showISSN{0362-1340}
\urldef\tempurl%
\url{https://doi.org/10.1145/2954679.2872410}
\showURL{%
\tempurl}


\bibitem[Izraelevitz et~al\mbox{.}(2016b)]%
        {IMS16}
\bibfield{author}{\bibinfo{person}{Joseph Izraelevitz},
  \bibinfo{person}{Hammurabi Mendes}, {and} \bibinfo{person}{Michael~L.
  Scott}.} \bibinfo{year}{2016}\natexlab{b}.
\newblock \showarticletitle{Linearizability of Persistent Memory Objects Under
  a Full-System-Crash Failure Model}. In \bibinfo{booktitle}{\emph{Proceedings
  of the 30th International Symposium of Distributed Computing}} (Vienna,
  Austria) \emph{(\bibinfo{series}{DISC '16}, Vol.~\bibinfo{volume}{LNCS
  9888})}. \bibinfo{publisher}{Springer}, \bibinfo{pages}{313--327}.
\newblock


\bibitem[Liu et~al\mbox{.}(2018)]%
        {LI+18}
\bibfield{author}{\bibinfo{person}{Qingrui Liu}, \bibinfo{person}{Joseph
  Izraelevitz}, \bibinfo{person}{Se~Kwon Lee}, \bibinfo{person}{Michael~L.
  Scott}, \bibinfo{person}{Sam~H. Noh}, {and} \bibinfo{person}{Changhee Jung}.}
  \bibinfo{year}{2018}\natexlab{}.
\newblock \showarticletitle{IDO: Compiler-Directed Failure Atomicity for
  Nonvolatile Memory}. In \bibinfo{booktitle}{\emph{Proceedings of the 51st
  Annual IEEE/ACM International Symposium on Microarchitecture}} (Fukuoka,
  Japan) \emph{(\bibinfo{series}{MICRO-51})}. \bibinfo{publisher}{IEEE Press},
  \bibinfo{pages}{258--270}.
\newblock
\showISBNx{9781538662403}
\urldef\tempurl%
\url{https://doi.org/10.1109/MICRO.2018.00029}
\showDOI{\tempurl}


\bibitem[Magnusson et~al\mbox{.}(1994)]%
        {MLH94}
\bibfield{author}{\bibinfo{person}{Peter~S. Magnusson}, \bibinfo{person}{Anders
  Landin}, {and} \bibinfo{person}{Erik Hagersten}.}
  \bibinfo{year}{1994}\natexlab{}.
\newblock \showarticletitle{{Queue Locks on Cache Coherent Multiprocessors}}.
  In \bibinfo{booktitle}{\emph{{Proceedings of the 8th International Parallel
  Processing Symposium}}}. \bibinfo{pages}{165--171}.
\newblock


\bibitem[Mellor-Crummey and Scott(1991)]%
        {MCS91}
\bibfield{author}{\bibinfo{person}{John~M Mellor-Crummey} {and}
  \bibinfo{person}{Michael~L Scott}.} \bibinfo{year}{1991}\natexlab{}.
\newblock \showarticletitle{Algorithms for scalable synchronization on
  shared-memory multiprocessors}.
\newblock \bibinfo{journal}{\emph{ACM Transactions on Computer Systems (TOCS)}}
  \bibinfo{volume}{9}, \bibinfo{number}{1} (\bibinfo{year}{1991}),
  \bibinfo{pages}{21--65}.
\newblock


\bibitem[Michael(2003)]%
        {M03}
\bibfield{author}{\bibinfo{person}{Maged~M. Michael}.}
  \bibinfo{year}{2003}\natexlab{}.
\newblock \showarticletitle{CAS-Based Lock-Free Algorithm for Shared Deques}.
  In \bibinfo{booktitle}{\emph{Euro-Par 2003 Parallel Processing}},
  \bibfield{editor}{\bibinfo{person}{Harald Kosch},
  \bibinfo{person}{L{\'a}szl{\'o} B{\"o}sz{\"o}rm{\'e}nyi}, {and}
  \bibinfo{person}{Hermann Hellwagner}} (Eds.). \bibinfo{publisher}{Springer
  Berlin Heidelberg}, \bibinfo{address}{Berlin, Heidelberg},
  \bibinfo{pages}{651--660}.
\newblock
\showISBNx{978-3-540-45209-6}


\bibitem[Michael and Scott(1996)]%
        {MSQUEUE96}
\bibfield{author}{\bibinfo{person}{Maged~M Michael} {and}
  \bibinfo{person}{Michael~L Scott}.} \bibinfo{year}{1996}\natexlab{}.
\newblock \showarticletitle{Simple, fast, and practical non-blocking and
  blocking concurrent queue algorithms}. In
  \bibinfo{booktitle}{\emph{Proceedings of the fifteenth annual ACM symposium
  on Principles of distributed computing}}. \bibinfo{pages}{267--275}.
\newblock


\bibitem[Morrison and Afek(2013)]%
        {LCRQ13}
\bibfield{author}{\bibinfo{person}{Adam Morrison} {and} \bibinfo{person}{Yehuda
  Afek}.} \bibinfo{year}{2013}\natexlab{}.
\newblock \showarticletitle{Fast concurrent queues for x86 processors}. In
  \bibinfo{booktitle}{\emph{Proceedings of the 18th ACM SIGPLAN symposium on
  Principles and practice of parallel programming}}. \bibinfo{pages}{103--112}.
\newblock


\bibitem[Oyama et~al\mbox{.}(1999)]%
        {OTY99}
\bibfield{author}{\bibinfo{person}{Yoshihiro Oyama}, \bibinfo{person}{Kenjiro
  Taura}, {and} \bibinfo{person}{Akinori Yonezawa}.}
  \bibinfo{year}{1999}\natexlab{}.
\newblock \showarticletitle{{Executing parallel programs with synchronization
  bottlenecks efficiently}}. In \bibinfo{booktitle}{\emph{{Proceedings of
  International Workshop on Parallel and Distributed Computing for Symbolic and
  Irregular Applications (PDSIA '99)}}}. \bibinfo{pages}{182--204}.
\newblock


\bibitem[{PMDK}({[n.\,d.]})]%
        {PMDK-web}
\bibfield{author}{\bibinfo{person}{{PMDK}}.}
  \bibinfo{year}{[n.\,d.]}\natexlab{}.
\newblock \bibinfo{title}{The Persistent Memory Development Kit.
  https://github.com/pmem/pmdk/}.
\newblock
\newblock
\urldef\tempurl%
\url{https://github.com/pmem/pmdk/}
\showURL{%
\tempurl}


\bibitem[Ramalhete et~al\mbox{.}(2019)]%
        {RC+19}
\bibfield{author}{\bibinfo{person}{Pedro Ramalhete}, \bibinfo{person}{Andreia
  Correia}, \bibinfo{person}{Pascal Felber}, {and} \bibinfo{person}{Nachshon
  Cohen}.} \bibinfo{year}{2019}\natexlab{}.
\newblock \showarticletitle{OneFile: A wait-free persistent transactional
  memory}. In \bibinfo{booktitle}{\emph{2019 49th Annual IEEE/IFIP
  International Conference on Dependable Systems and Networks (DSN)}}. IEEE,
  \bibinfo{pages}{151--163}.
\newblock


\bibitem[Singh et~al\mbox{.}(pear)]%
        {SMF26PPoPP}
\bibfield{author}{\bibinfo{person}{Ajay Singh}, \bibinfo{person}{Nikolaos
  Metaxakis}, {and} \bibinfo{person}{Panagiota Fatourou}.} \bibinfo{year}{2026
  (to appear)}\natexlab{}.
\newblock \showarticletitle{Sharded Elimination and Combining for
  Highly-Efficient Concurrent Stacks}. In \bibinfo{booktitle}{\emph{Proceedings
  of ACM SIGPLAN Symposium on Principles and Practice of Parallel Programming
  (PPoPP)}}. Sydney, Australia.
\newblock


\bibitem[Sundell and Tsigas(2005)]%
        {ST05}
\bibfield{author}{\bibinfo{person}{H{\aa}kan Sundell} {and}
  \bibinfo{person}{Philippas Tsigas}.} \bibinfo{year}{2005}\natexlab{}.
\newblock \showarticletitle{Lock-Free and Practical Doubly Linked List-Based
  Deques Using Single-Word Compare-and-Swap}. In
  \bibinfo{booktitle}{\emph{Principles of Distributed Systems}},
  \bibfield{editor}{\bibinfo{person}{Teruo Higashino}} (Ed.).
  \bibinfo{publisher}{Springer Berlin Heidelberg}, \bibinfo{address}{Berlin,
  Heidelberg}, \bibinfo{pages}{240--255}.
\newblock
\showISBNx{978-3-540-31584-1}


\bibitem[Treiber(1986)]%
        {SPPTr}
\bibfield{author}{\bibinfo{person}{R~Kent Treiber}.}
  \bibinfo{year}{1986}\natexlab{}.
\newblock \bibinfo{booktitle}{\emph{Systems programming: Coping with
  parallelism}}.
\newblock \bibinfo{publisher}{International Business Machines Incorporated,
  Thomas J. Watson Research~…}.
\newblock


\bibitem[Volos et~al\mbox{.}(2011)]%
        {VT+11}
\bibfield{author}{\bibinfo{person}{Haris Volos}, \bibinfo{person}{Andres~Jaan
  Tack}, {and} \bibinfo{person}{Michael~M. Swift}.}
  \bibinfo{year}{2011}\natexlab{}.
\newblock \showarticletitle{Mnemosyne: Lightweight Persistent Memory}.
\newblock \bibinfo{journal}{\emph{SIGPLAN Not.}} \bibinfo{volume}{46},
  \bibinfo{number}{3} (\bibinfo{date}{March} \bibinfo{year}{2011}),
  \bibinfo{pages}{91--104}.
\newblock
\showISSN{0362-1340}
\urldef\tempurl%
\url{https://doi.org/10.1145/1961296.1950379}
\showURL{%
\tempurl}


\bibitem[Xu et~al\mbox{.}(2021)]%
        {XIS21}
\bibfield{author}{\bibinfo{person}{Yi Xu}, \bibinfo{person}{Joseph
  Izraelevitz}, {and} \bibinfo{person}{Steven Swanson}.}
  \bibinfo{year}{2021}\natexlab{}.
\newblock \showarticletitle{Clobber-NVM: Log Less, Re-Execute More}. In
  \bibinfo{booktitle}{\emph{Proceedings of the 26th ACM International
  Conference on Architectural Support for Programming Languages and Operating
  Systems}} (Virtual, USA) \emph{(\bibinfo{series}{ASPLOS 2021})}.
  \bibinfo{publisher}{Association for Computing Machinery},
  \bibinfo{address}{New York, NY, USA}, \bibinfo{pages}{346--359}.
\newblock
\showISBNx{9781450383172}
\urldef\tempurl%
\url{https://doi.org/10.1145/3445814.3446730}
\showDOI{\tempurl}


\end{thebibliography}
